\documentclass[aps,prl,twocolumn,superscriptaddress,longbibliography,nofootinbib,floatfix]{revtex4-2}
\usepackage{amsmath,amssymb,bm,graphicx,xcolor}
\usepackage[T1]{fontenc}
\usepackage{newtxtext,newtxmath}
\usepackage[colorlinks=true]{hyperref}
\definecolor{LinkMagenta}{HTML}{AC215B}
\definecolor{CiteTeal}{HTML}{10666D}
\definecolor{UrlViolet}{HTML}{7740AF}
\definecolor{headcolor}{HTML}{4A2C8F}
\hypersetup{linkcolor=LinkMagenta,citecolor=CiteTeal,urlcolor=UrlViolet}
\usepackage[nameinlink,noabbrev]{cleveref}
\crefname{equation}{Eq.}{Eqs.}
\Crefname{equation}{Equation}{Equations}
\crefname{figure}{Fig.}{Figs.}
\Crefname{figure}{Figure}{Figures}
\crefname{section}{Sec.}{Secs.}
\Crefname{section}{Section}{Sections}
\crefname{subsection}{Sec.}{Secs.}
\graphicspath{{figures/}}

\newcommand{\runinhead}[1]{\textit{\textcolor{headcolor}{#1.}}---}
\makeatletter
\newcounter{mainsec}
\renewcommand{\themainsec}{\Roman{mainsec}}

\newcommand{\mainsec}[2]{\par\refstepcounter{mainsec}\label{#1}\runinhead{\themainsec.\ #2}}
\newcounter{emsec}\renewcommand{\theemsec}{\Alph{emsec}}

\newcommand{\emsec}[2]{\par\refstepcounter{emsec}\label{#1}\pdfbookmark[2]{\theemsec. #2}{emsec.\theemsec}\setcounter{equation}{0}\runinhead{\theemsec.\ #2}}
\@booleanfalse\acknowledgments@sw
\makeatother
\crefname{mainsec}{Sec.}{Secs.}
\Crefname{mainsec}{Section}{Sections}
\crefname{emsec}{End Matter}{End Matter}
\Crefname{emsec}{End Matter}{End Matter}

\newcommand{\dd}{\mathrm d}
\newcommand{\ii}{\mathrm i}
\newcommand{\ee}{\mathrm e}
\newcommand{\erfc}{\operatorname{erfc}}
\newcommand{\erfcx}{\operatorname{erfcx}}
\newcommand{\avg}[1]{\langle#1\rangle}
\newcommand{\Pe}{\mathrm{Pe}}
\newcommand{\Ptr}{\Pi_{\rm trail}}
\newcommand{\Pld}{\Pi_{\rm lead}}
\newcommand{\xe}{x_\varepsilon}
\newcommand{\papertitle}{Emergence of Dynamic Universality in Stationary Casimir Forces}
\hypersetup{pdftitle={Emergence of Dynamic Universality in Stationary Casimir Forces},pdfauthor={Yiyang Liu, Ruizhe Shen, Xianquan Yan}}

\begin{document}
\let\savedaddcontentsline\addcontentsline
\makeatletter\let\addcontentsline\@gobblethree\makeatother

\title{\papertitle}
\author{Yiyang Liu}
\affiliation{Department of Physics, National University of Singapore, Singapore 117551}
\author{Ruizhe Shen}
\email{e0554228@u.nus.edu}
\affiliation{Department of Physics, National University of Singapore, Singapore 117551}
\author{Xianquan Yan}
\email{yanx@u.nus.edu}
\affiliation{Department of Physics, National University of Singapore, Singapore 117551}
\affiliation{Department of Computer Science, National University of Singapore, Singapore 117417}

\begin{abstract}
Universal behavior near continuous phase transitions governs not only the equilibrium properties of matter but also how it evolves toward equilibrium. While the former can be accessed through stationary observables, the latter is conventionally revealed through time-dependent measurements. Here we show that universal critical dynamics can be encoded in a stationary mechanical force. Two parallel plates moving together at constant speed $u$ through a critical medium with a nonconserved order parameter constitute a \textbf{\textit{Casimir clock}}: the leading plate suppresses fluctuations, and the trailing plate probes their recovery a time $L/u$ later, so that the separation $L$ becomes the age of the recovering medium. Remarkably, motion changes the observable that governs the interaction from the stress tensor to the bulk energy density. As a result, the stationary force obeys the universal scaling law $L^{-(d-1/\nu)/z}$, in sharp contrast to the equilibrium Casimir law $L^{-d}$, where $d$ is the spatial dimension and $\nu$ and $z$ are the correlation-length and dynamic critical exponents. We establish this law through an exact Gaussian solution, a closed-form crossover for an interacting large-$N$ field, and large-scale simulations of the three-dimensional Ising universality class, to our knowledge the first simulations of a nonequilibrium critical Casimir force beyond mean-field theory. Furthermore, we show that an algebraically long-ranged force can persist despite a finite gap in the relaxation spectrum between the plates, a mechanical manifestation of non-normal dynamics. We propose an optical implementation in nematic liquid crystals, which can extract dynamical information without global quenches or time-resolved detection. Our findings extend critical Casimir universality from static to dynamic phenomena and open a route to probing universal relaxation through stationary spatial measurements.
\end{abstract}
\maketitle

\mainsec{sec:intro}{Introduction}%
Fluctuation-induced forces translate collective fluctuations into measurable mechanical interactions~\cite{Casimir1948,Kardar1999}. Near continuous phase transitions, the confinement of critical fluctuations generates universal Casimir forces~\cite{Fisher1978,Krech1994,Garcia1999,Fukuto2005,Hucht2007,Vasilyev2009,Dantchev2023}, which have been directly measured~\cite{Hertlein2008} and exploited to control soft matter~\cite{Soyka2008,Nguyen2013,Maciolek2018,Schmidt2023,Wang2024,Gambassi2024}. Their universality, however, is fundamentally static. Since the stress tensor has scaling dimension $d$, the equilibrium force per unit area between parallel plates separated by $L$ decays at criticality as $T/L^d$~\cite{Krech1994,Gambassi2009,Dantchev2023}, where $T$ is the temperature and $d$ the spatial dimension. The universal laws governing critical relaxation remain inaccessible to this equilibrium force.
\begin{figure}[t]
\includegraphics{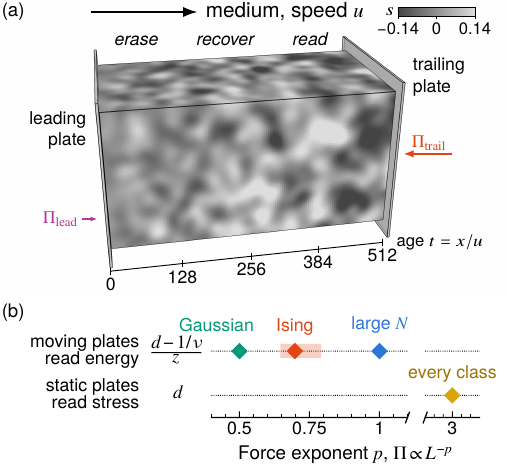}
\caption{\textbf{Moving plates turn separation into age and make the force exponent dynamic.} (a)~Simulated wake of the critical three-dimensional Ising class between comoving vacancy plates (improved Blume--Capel model, $L=512$, $u=1$ site per sweep, cross section $256^2$, \cref{em:ising}). Gray levels show the order parameter $s$ of one snapshot, block-averaged and smoothed over ten lattice spacings, from dark ($s<0$) through mid-gray (the erased state, $s=0$) to light ($s>0$). The leading plate erases the fluctuations, which recover with age $t=x/u$ before reaching the trailing plate at $t=L/u$. Arrows mark the forces on the trailing (vermillion) and leading (purple) plates, not to scale. (b)~Decay exponent $p$ of the force, $\Pi\propto L^{-p}$. Static plates read the stress, $p=d=3$ for every universality class with short-range interactions (gold). Comoving plates read the energy density, $p=(d-1/\nu)/z$: $1/2$ for the Gaussian field (green), $1$ for large $N$ (blue), and $0.698$ for the Ising class (vermillion diamond), consistent with the simulated $0.72(7)$ at $u=1$ (shaded).}
\label{fig:concept}
\end{figure}

Dynamic universality, characterized by conservation laws and the scaling of the relaxation time $\tau\propto\xi^z$~\cite{Hohenberg1977,Folk2006,Tauber2014}, is conventionally probed through time-dependent measurements following quenches~\cite{Huse1989,Janssen1989,Zheng1998,Godreche2000,Calabrese2005,Joubaud2009}. Nonequilibrium studies have revealed transient Casimir forces~\cite{Gambassi2006,Gambassi2008,Dean2010,Furukawa2013,Rohwer2017,Rohwer2018,Gross2019}, dynamics-dependent drag and memory effects~\cite{Furukawa2013,Demery2010,Demery2011,Hanke2013,Gross2021,Venturelli2022,Venturelli2023,Pruszczyk2025,Gambassi2026}, and stationary nonreciprocal interactions between driven bodies~\cite{Bartolo2003,Dzubiella2003,Hayashi2006,Khair2007,Buenzli2008,MejiaMonasterio2011,Ivlev2015,Rohwer2019,Fruchart2026}. Yet transient forces fade as the medium relaxes, drag acts on a single body, and the steady forces between driven bodies are set by the drive rather than by a universal law of recovery. A central question therefore remains: \textit{can the spatial scaling of a stationary force encode universal critical dynamics, without global quenches or time-resolved detection?}

Here we show that it can, by introducing a \textbf{\textit{Casimir clock}}: two parallel plates that move together at constant speed $u$ through a critical medium with a nonconserved order parameter [\cref{fig:concept}(a)]. The leading plate suppresses fluctuations, preparing a recovering medium that reaches the trailing plate after a transit time $L/u$. The separation between the plates thus encodes the time elapsed since the local erasure of fluctuations, as in flows that convert the age of a quench into downstream distance~\cite{Sano2016}. Crucially, motion changes how the boundary probes the medium. Whereas a static plate couples to the stress tensor, the drift layer of the trailing plate makes its interaction sensitive to the bulk energy-density operator, whose scaling dimension is $d-1/\nu$, with $\nu$ the correlation-length exponent. The stationary interaction force on the trailing plate therefore inherits the temporal scaling of the critical energy deficit, $\Ptr(L)\propto L^{-(d-1/\nu)/z}$, in striking contrast to the equilibrium law $L^{-d}$ [\cref{fig:concept}(b)]. The spatial decay of a stationary mechanical force thereby becomes a direct signature of dynamic critical universality.

We establish this mechanism through an exact Gaussian solution, a general scaling theory for nonconserved relaxational dynamics, a closed-form crossover in the interacting large-$N$ limit, and large-scale simulations of the three-dimensional Ising universality class. These simulations are, to our knowledge, the first of a nonequilibrium critical Casimir force beyond mean-field theory~\cite{Furukawa2013,Gross2018}, whereas earlier simulations of sliding Ising systems addressed magnetic friction~\cite{Kadau2008,Hucht2009}. Away from criticality, the range of the force measures a relaxation time: it is the distance $u\tau\propto u\xi^z$ that the medium travels during $\tau$. Moreover, the algebraic interaction persists even when the relaxation spectrum is gapped, a mechanical consequence of non-normal dynamics. We further propose an optical realization in nematic liquid crystals (\cref{sec:experiment}). Our results thus extend the universality of critical Casimir forces from static to dynamic phenomena, turning the spatial dependence of a stationary force into a measurement of universal relaxation.

\begin{figure*}[t]
\includegraphics{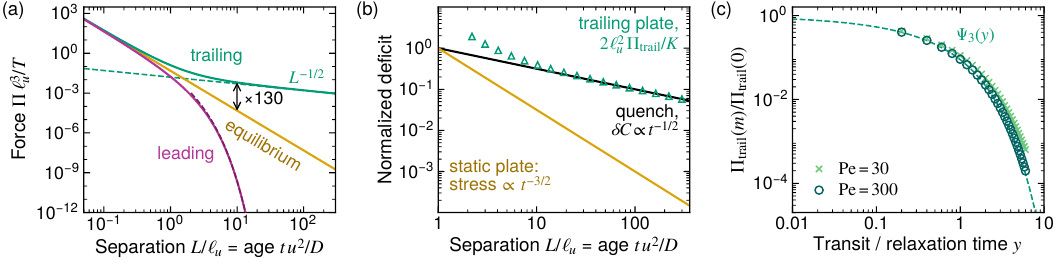}
\caption{\textbf{The exact Gaussian clock reads the variance deficit of a critical quench.} (a)~Exact forces in units of $T/\ell_u^3$ versus $\Pe=L/\ell_u$ for the three-dimensional critical Gaussian field between hard plates. The trailing force (green) leaves the equilibrium law $T\zeta(3)/(8\pi L^3)$ (gold) for the $L^{-1/2}$ asymptote of \cref{eq:gaussian} (dashed) and exceeds the equilibrium force $130$-fold at $\Pe=10$ (arrow). The leading force (purple) vanishes as $\ee^{-\sqrt2\,\Pe}$ (dashed). (b)~The trailing force converted by \cref{eq:clock} (green triangles, the same for every speed in these units) approaches the variance deficit $\delta C\propto t^{-1/2}$ of a homogeneous critical quench at $t=L/u$ (black), whereas a static plate after the same quench reads the stress deficit, which recovers as $t^{-3/2}$ (gold). Deficits are normalized at $t=D/u^2$. (c)~Away from criticality the ratio $\Ptr(m)/\Ptr(0)$ at $\Pe=30$ (light-green crosses) and $300$ (dark-teal circles) approaches the screening function $\Psi_3(y)$ of \cref{eq:mass} (dashed). The variable $y=(L/u)/(\xi^2/2D)$ is the transit time over the relaxation time, so the range is $u\xi^2/2D$.}
\label{fig:gaussian}
\end{figure*}

\mainsec{sec:model}{Model}%
We consider a real field $\phi$ with energy $H_0=(K/2)\int\dd^dr\,[(\nabla\phi)^2+m^2\phi^2]$ and purely relaxational dynamics without a conservation law~\cite{Hohenberg1977}. Without a conservation law the order parameter can be removed locally, which is what allows a plate to erase it. Each plate is a pinning potential $(c/2)\int\dd^{d-1}r\,\phi^2$ translated at velocity $-u\hat{\bm x}$ through the medium at rest. A potential, unlike a solid body, moves through the medium without making it flow. Strong pinning imposes $\phi=0$, the ordinary surface universality class~\cite{Diehl1997}. In the frame of the plates, with the leading plate at $x=0$ and the trailing plate at $x=L$, the field obeys
\begin{equation}
 \partial_t\phi=D\nabla^2\phi-u\partial_x\phi-Dm^2\phi+\eta,\qquad D=\Gamma K,
 \label{eq:model}
\end{equation}
with mobility $\Gamma$ and $\avg{\eta(\bm r,t)\eta(\bm r',t')}=2\Gamma T\delta^{(d)}(\bm r-\bm r')\delta(t-t')$. Temperature is measured in energy units and $\xi=1/m$.

The force on a hard plate is the difference of the normal stresses $(K/2)\avg{(\partial_x\phi)^2}$ on its two faces~\cite{Dean2010,Bitbol2011}. An isolated moving plate already feels a drag~\cite{Demery2011}, so we define the interaction as the change of each plate's load caused by its partner and write $\Ptr$ and $\Pld$ for the resulting attraction toward the other plate (\cref{em:protocol}). The two need not be equal, because the drive that maintains the motion and the dissipative medium exchange momentum with the plates.

\mainsec{sec:clock}{Separation as age}%
The stationary covariance accumulates noise of different ages, $C=2\Gamma T\int_0^\infty\dd t\,U(t)U^\dagger(t)$, where $U(t)$ is the response between the plates~\cite{RodriguezLopez2011}. At large P\'eclet number $\Pe=uL/D$, the transit time $L/u$ is much shorter than the diffusion time $L^2/D$. Noise older than $L/u$ is erased by the leading plate, leaving the arriving medium with the same variance deficit as a homogeneous critical quench of age $L/u$. Since each mode recovers its equilibrium variance $T/(Kk^2)$ at rate $2Dk^2$, modes with $k\lesssim(DL/u)^{-1/2}$ remain suppressed.

The trailing plate converts this deficit into a force through the drift layer of width $\ell_u=D/u$, within which the arriving field vanishes. Using $\partial_x\phi\simeq-\phi/\ell_u$, the inner-face stress becomes $(K/2\ell_u^2)\avg{\phi^2}$. Subtracting the isolated-plate reference gives the attractive interaction
\begin{equation}
 \Ptr\simeq\frac{K}{2\ell_u^{2}}\,\delta C\!\left(\frac Lu\right),
 \quad
 \delta C(t)=2\Gamma T\!\int_t^\infty\!
 \frac{\dd t'}{(8\pi Dt')^{d/2}},
 \label{eq:clock}
\end{equation}
where $\delta C(t)$ is the variance deficit following a homogeneous critical quench from $\phi=0$. The exact resolvent of \cref{eq:model} yields the three-dimensional asymptotic forces
\begin{equation}
 \Ptr\simeq\frac{T}{8\sqrt2\,\pi^{3/2}\ell_u^{5/2}L^{1/2}},
 \quad
 \Pld\simeq\frac{T\Pe^{1/2}\ee^{-\sqrt2\,\Pe}}
 {2^{3/4}\pi^{3/2}L^3}
 \label{eq:gaussian}
\end{equation}
(\cref{sec:S-exact,sec:S-age,sec:S-lead}).

As $\Pe$ increases, the trailing force crosses from the equilibrium law $T\zeta(3)/(8\pi L^3)$ to the much slower $L^{-1/2}$ decay [\cref{fig:gaussian}(a)]. At $\Pe=10$ it already exceeds the equilibrium force $130$-fold, a fluctuation analogue of drafting, in which a follower rides in the depleted wake of a leader. The leading force, by contrast, is exponentially suppressed, because fluctuations must propagate against the drift to reach it, and at $\Pe=10$ it is only $3.6\times10^{-8}$ of the trailing force.

\begin{figure*}[t]
\includegraphics{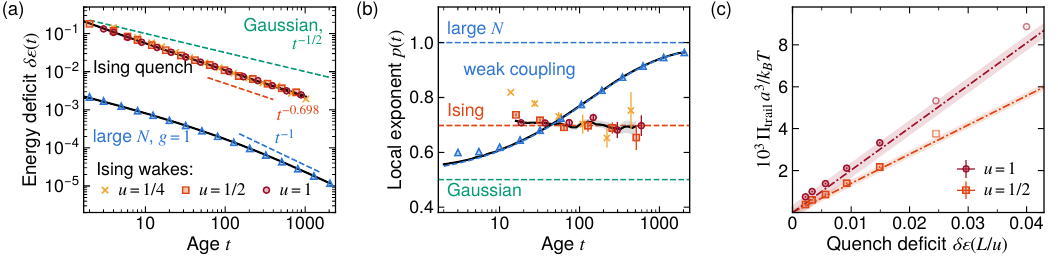}
\caption{\textbf{Interactions shift the exponent $(d-1/\nu)/z$ away from its Gaussian value $1/2$, and the trailing force in the Ising simulations is proportional to the quench deficit.} (a)~Energy deficits versus age $t$ (in sweeps for the Ising class). Ising wakes at $u=1/4$, $1/2$, and $1$ (orange crosses, vermillion squares, crimson circles) follow a homogeneous quench from $s\equiv0$ on a $256^3$ lattice (black line). The large-$N$ wake at $g=1$ (blue triangles) follows its own quench (black line), and both are shifted down tenfold. Dashed guides have slopes $-1/2$ (green), $-0.698$ (vermillion), and $-1$ (blue). (b)~Local exponents $p(t)=-\dd\ln\delta\varepsilon/\dd\ln t$ of the same wakes (symbols, Ising points offset for clarity) and quenches (black lines), over windows $[t/2,2t]$ for the Ising class, with standard errors for its wakes and a $68\%$ band for its quench. The weak-coupling crossover of \cref{eq:Q} (blue dashed) lies on the large-$N$ quench. The earliest wake points precede the window $ut\gg\xi(t)$. (c)~The Ising trailing force, the excess erasure work per unit displacement in units of $k_BT/a^3$, is proportional to the quench deficit at $t=L/u$ for $u=1$ and $1/2$ (dash-dotted fits for $L/u\ge64$, \cref{em:ising}). Faded open symbols mark ages $L/u<64$, before both speeds reach the window $ut\gg\xi(t)$. Bands show the uncertainty of the isolated-plate reference, which shifts all points of one speed together; the points use its central value, and the fits allow for this shift.}\label{fig:interacting}
\end{figure*}

\mainsec{sec:energy}{Energy density, not stress}%
A static plate probes the stress $(K/2)\avg{(\partial_x\phi)^2}$, whose deficit after a Gaussian critical quench decays as $t^{-d/2}$~\cite{Dean2010}. At the moving trailing plate, the drift layer replaces each spatial derivative by a factor $1/\ell_u$, making the force sensitive to the variance $\avg{\phi^2}$, whose deficit decays more slowly as $t^{-(d-2)/2}$ [\cref{fig:gaussian}(b)]. Motion thus changes the effective scaling operator from the stress tensor of dimension $d$ to the energy operator $\varepsilon$ of dimension $\xe=d-1/\nu$.

This mechanism extends beyond Gaussian theory to nonconserved relaxational critical media in the regime $\ell_u\ll\xi(L/u)\ll L$, where $\xi(t)\propto t^{1/z}$ is the growing correlation length (\cref{sec:S-scaling}). The first inequality permits a local operator expansion of the boundary stress: the identity contribution cancels upon subtracting the isolated-plate load, while symmetry under $\phi\to-\phi$ excludes the order parameter. The leading contribution is therefore the energy operator (\cref{em:general}), giving
\begin{equation}
 \Ptr\simeq\mathcal C_u\,\delta\varepsilon\!\left(\frac Lu\right)
 \propto L^{-(d-1/\nu)/z},
 \label{eq:general}
\end{equation}
where $\delta\varepsilon(t)$ is the energy deficit following a critical quench and $\mathcal C_u$ is a separation-independent boundary coefficient, equal to $K/(2\ell_u^2)$ in the Gaussian theory. The second inequality ensures bulk critical relaxation: for $z>1$, the leading plate crosses a correlation volume faster than it relaxes, preparing the short-range initial state of a critical quench~\cite{Janssen1989,Calabrese2005}. \Cref{eq:clock} recovers the Gaussian limit with $\nu=1/2$ and $z=2$.

\begin{figure*}[t]
\includegraphics{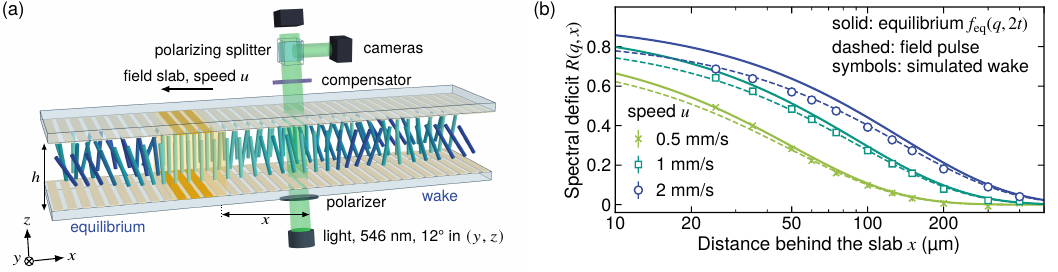}
\caption{\textbf{A nematic liquid crystal can read the clock optically, at room temperature and with standard instruments.} (a)~Proposed optical reading. A slab of electric field, switched along stripe electrodes with graded edges, moves at speed $u$ through a homeotropic 5CB cell and erases the director fluctuations (rods, colored by tilt), and an oblique beam reads the recovering wake a distance $x$ behind it. (b)~Spectral deficit $R(q,x)$ of the wake in a $20~\mu$m cell from one simulated measurement with $300$~s of data per state (symbols, with resampled standard errors) at $u=0.5$, $1$, and $2$~mm/s and $q_y=0.12$, $0.14$, and $0.20~\mu$m$^{-1}$ (yellow-green, teal, indigo), compared with the equilibrium correlation $f_{\rm eq}(q,2t)$ (solid) and a field pulse in the same sample (dashed). Ages $t=(x+10~\mu{\rm m})/u$ count from the half-voltage edge of the slab. Parameters are given in \cref{em:nematic}.}
\label{fig:nematic}
\end{figure*}

\mainsec{sec:range}{Range away from criticality}%
Away from criticality, a finite mass $m$ suppresses fluctuations of age $t$ by $\ee^{-2Dm^2t}$. For $\Pe\to\infty$ and $m\to0$ at fixed $y=2Dm^2L/u$, \cref{eq:clock} gives
\begin{equation}
 \frac{\Ptr(m)}{\Ptr(0)}\longrightarrow\Psi_3(y)=\ee^{-y}-\sqrt{\pi y}\,\erfc\sqrt y
 \label{eq:mass}
\end{equation}
in three dimensions [\cref{fig:gaussian}(c)]. The force extends over the range $\ell_{\rm F}\simeq u\xi^2/(2D)$, the distance the medium travels during the relaxation time $\xi^2/2D$, which exceeds the equilibrium range $\xi/2$ by the factor $u\xi/D$. With dynamic scaling, $\ell_{\rm F}\propto u\xi^z$, so the range itself measures a relaxation time.

\mainsec{sec:largeN}{Large-$N$ crossover}%
At criticality, interactions change the recovery law, and the clock follows. For the critical $O(N)$ field with interaction density $g(\bm\phi^2)^2/(4N)$ at $N\to\infty$~\cite{Moshe2003,Diehl2012}, the self-consistent mass $m^2(x)=g[C(x,x)-C_{\rm b}]$, with $C_{\rm b}$ the critical variance, becomes negative in the fluctuation-depleted wake and accelerates its recovery. In the limit $g\to0$ at fixed $g\sqrt{L/u}$, with $D=\Gamma=T=K=1$, the stationary wake reduces to a homogeneous quench, which gives
\begin{equation}
 \frac{\Ptr(g)}{\Ptr(0)}\longrightarrow\mathcal Q(w)=\frac{1}{\erfcx(w)}-\sqrt{\pi}\,w,
 \label{eq:Q}
\end{equation}
where $w=g\sqrt{L/u}/(2\sqrt{2}\pi)$ and $\erfcx(w)=\ee^{w^2}\erfc(w)$ (\cref{sec:S-largeN}). The crossover from $\mathcal Q(0)=1$ to $\mathcal Q(w)\simeq\sqrt{\pi}/(2w)$ raises the force exponent from $1/2$ to $1$, the value of $(d-1/\nu)/z$ at the large-$N$ fixed point, where $\nu=1$ and $z=2$. At finite coupling, a lattice solution of the stationary wake and an independent homogeneous quench agree within $2\times10^{-4}$ at the largest ages, without adjustable parameters, and show the same crossover [\cref{fig:interacting}(a,b) and \cref{fig:S-largeN}(a)].

\mainsec{sec:ising}{Ising simulations}%
We test \cref{eq:general} in the three-dimensional Ising universality class with large-scale simulations of the improved Blume--Capel model~\cite{Blume1966,Capel1966,Hasenbusch2010} on lattices of nearly $10^8$ spins. Heat-bath updates give purely relaxational dynamics without a conservation law, with $z=2.0245$~\cite{Hasenbusch2020}, and planes of vacant sites ($s=0$) act as hard plates [\cref{fig:concept}(a)]. We translate the medium past the plates, which leaves its bulk Boltzmann weight invariant, so only the plates drive it out of equilibrium (\cref{em:ising}). The stationary wake reproduces the energy deficit of a homogeneous quench within $3\%$ once $ut\gg\xi(t)$ [\cref{fig:interacting}(a) and \cref{fig:S-ising}(a)]. The quench exponent $0.700(5)$ and the late-age exponents of the wake agree with the prediction $(d-1/\nu)/z=0.698$ for $\nu=0.62997$~\cite{Chang2025} [\cref{fig:interacting}(b)]. The trailing force, measured as the excess work per unit displacement needed to erase the arriving medium, is proportional to $\delta\varepsilon(L/u)$ over $64\le L/u\le1024$ sweeps [\cref{fig:interacting}(c)], and direct fits give the exponents $0.72(7)$ at $u=1$ and $0.64(6)$ at $u=1/2$. The Ising clock thus reads the Ising recovery law.

\mainsec{sec:gap}{Spectral gap and force range}%
The clock also separates what a relaxation spectrum does and does not control. The drift makes the generator of \cref{eq:model} non-normal~\cite{Reddy1994}. Between hard plates, the imaginary gauge transformation behind the non-Hermitian skin effect~\cite{Hatano1996,Hatano1997,Yao2018,Song2019,Okuma2020,Shen2022,Qin2024,Shen2024,Shen2025,Shen2025b} maps it onto a Hermitian operator whose modes all decay at least at the rate $u^2/4D$, uniformly in $L$ and even at criticality. A gapped spectrum would ordinarily imply short-range correlations, and the leading force does decay exponentially. The trailing force does not, because the transformation is exponentially ill-conditioned (\cref{em:gap}). Its reach is fixed by the recovery law rather than by the spectral gap, a mechanical instance of the separation between spectral gap and relaxation time in non-normal dynamics~\cite{Trefethen2005,Mori2020,Haga2021}.

\mainsec{sec:experiment}{Experimental proposal}%
A nematic liquid crystal can realize the Gaussian clock at room temperature, without tuning to a critical point, because its director fluctuations are Goldstone modes that relax without a conservation law~\cite{Orsay1969,Ajdari1991,Ajdari1992,deGennes1993}. An electric field along the director erases these fluctuations, so a slab of field can act as a plate. Switching an array of stripe electrodes in sequence translates the slab without making the liquid crystal flow [\cref{fig:nematic}(a)]. Graded voltages at its edges limit the director tilt driven by fringe fields, which would otherwise bias the readout (\cref{em:nematic}). We propose a readout with established parameters of the nematic 5CB~\cite{Majumdar2011,Skarp1980} and standard instruments.

The readout images the fluctuation deficit that sets the force. For linear relaxational dynamics with detailed balance, the fraction of the fluctuation spectrum still missing a distance $x$ behind the slab equals the equilibrium autocorrelation at twice the age,
\begin{equation}
 R(q,x)\equiv1-\frac{S(q,x)}{S_{\rm eq}(q)}\simeq f_{\rm eq}\!\left(q,\frac{2x}{u}\right),
 \label{eq:em-identity}
\end{equation}
where $S(q,x)$ is the static spectrum at wave vector $q$, $S_{\rm eq}(q)$ its equilibrium value, and $f_{\rm eq}(q,\tau)$ the normalized equilibrium intermediate scattering function (\cref{sec:S-nematic}). A stationary image of the wake would thus measure equilibrium dynamics. Because differential dynamic microscopy measures $f_{\rm eq}$ independently in the same sample~\cite{Cerbino2008,Giavazzi2014}, the test has no adjustable parameters. A slab of finite strength leaves part of the fluctuations, and a field pulse of the same duration in the same sample measures this remainder. In a $20~\mu$m homeotropic cell read by oblique phase imaging, the predicted wake agrees with the pulse within about $0.03$ at three speeds, and with $f_{\rm eq}$ to the same accuracy up to $1$~mm/s. A simulated measurement with $300$~s of data per state resolves it with standard errors near $0.01$ [\cref{fig:nematic}(b)].
\mainsec{sec:conclusion}{Conclusion}%
Equilibrium Casimir forces measure \textit{what} a critical medium is; our \textit{Casimir clock} (comoving plates) measures \textit{how} it recovers. The leading plate writes a quench into the medium, and the trailing plate reads it one transit time later through the energy density. The stationary force thereby inherits the exponent $(d-1/\nu)/z$ and a range set by the relaxation time, and force--distance curves become recovery curves recorded with a ruler. That the force stays algebraic over a gapped relaxation spectrum shows, moreover, that the reach of nonequilibrium forces~\cite{Kirkpatrick2013,Aminov2015,Dean2016,Mahdisoltani2021} need not be governed by the spectrum alone. Beyond critical Casimir physics, this spatial encoding of temporal information offers a general strategy for probing slow collective dynamics through stationary observables, with natural extensions to conserved order parameters, hydrodynamic modes, and other dynamic universality classes~\cite{Hinrichsen2000,Odor2004,Akgun2026}.

\begin{acknowledgments}
\runinhead{Acknowledgments}The authors used AI tools to assist with manuscript preparation and code development. All AI-generated content was reviewed and verified by the authors, who take full responsibility for this work.
\end{acknowledgments}

\runinhead{Data and code availability}The data and code that support the findings of this study are available from the corresponding author upon reasonable request.

\bibliography{references}

\onecolumngrid
\pdfbookmark[1]{End Matter}{endmatter}
\vspace{6pt}
\begin{center}{\large\textbf{\textcolor{headcolor}{End Matter}}}\end{center}
\vspace{2pt}
\twocolumngrid
\renewcommand{\theequation}{\theemsec\arabic{equation}}\renewcommand{\theHequation}{\theemsec\arabic{equation}}

\emsec{em:protocol}{Interaction and measurement protocol}%
The force on a plate at position $X$ is $-\avg{\partial H/\partial X}$ at fixed field~\cite{Dean2010,Bitbol2011}, where $H$ is $H_0$ plus the pinning potentials of the plates. For a hard plate it equals the difference of the normal stresses on its two faces (\cref{sec:S-force}). As in equilibrium, where separation-independent surface terms are discarded, the interaction is the change of a plate's load caused by its partner, so the load on an isolated plate moving at the same speed, which carries the drag, is subtracted. Reversing the motion exchanges the roles of the plates. Varying $L$ at fixed $u$ traces the recovery law, one age $L/u$ per separation, and varying $u$ at fixed $L/u$ tests the collapse onto age.

The plates need not be ideal. In the Gaussian theory a plate of pinning strength $c$ transmits the fraction $\mathcal T=u/(u+\Gamma c)$ of an arriving long-wavelength field. Plates with transmissions $\mathcal T_{\rm lead}$ and $\mathcal T_{\rm trail}$ multiply the trailing force by $(1-\mathcal T_{\rm lead}^2)(1-\mathcal T_{\rm trail})^2$ (\cref{sec:S-soft}). A thick plate made of a field that gives the fluctuations a coherence length $\xi_E$ converts the arriving variance with the coefficient $2K/(\xi_E+\sqrt{\xi_E^2+4\ell_u^2})^2$, which interpolates between the hard-plate value $K/2\ell_u^2$ and $K/2\xi_E^2$ (\cref{eq:S-thickslab}). \textbf{Neither changes the exponent of the force.} The continuum description requires $a\ll\ell_u\ll L$, with $a$ the microscopic length, and plates wider than the recovery length $\xi(L/u)$, which is $\sqrt{DL/u}$ in the Gaussian theory.

\emsec{em:general}{Operator expansion}%
The general law of \cref{eq:general} rests on the window $\ell_u\ll\xi(L/u)\ll L$ (\cref{sec:S-scaling}). The first inequality makes the arriving medium smooth on the scale of the drift layer, so the stress on the inner face of the trailing plate can be expanded in local operators of the arriving medium~\cite{Burkhardt1995,Eisenriegler1995}. The identity term is the load of an isolated plate and cancels in the interaction. The order parameter drops out because the plate acts symmetrically under $\phi\to-\phi$. \textbf{The leading remaining term is the energy operator.} Its coefficient $\mathcal C_u$ is set by the drift layer and does not depend on $L$. It equals $K/2\ell_u^2$ for the Gaussian field and is nonzero in all cases studied here, including the Ising values of \cref{em:ising}. The second inequality makes the deficit universal. Rescaling lengths by $b$ and times by $b^z$ multiplies the plate speed by $b^{z-1}$, so for $z>1$ the plate crosses each correlation volume much faster than that volume relaxes, and its passage prepares the short-range initial state of a critical quench~\cite{Janssen1989,Calabrese2005}. The medium of age $t$ lies a distance $ut$ behind the leading plate, far beyond the reach $\xi(t)$ of its boundary, and recovers as a bulk.

\emsec{em:ising}{Ising simulations}%
We simulate the improved Blume--Capel model, with spins $s_i\in\{0,\pm1\}$, at its critical point, where leading corrections to scaling vanish~\cite{Hasenbusch2010}, with checkerboard heat-bath sweeps as the unit of time (\cref{sec:S-ising}). Planes of vacant sites, which decouple their neighbors, act as hard plates of the ordinary surface class. Instead of moving the plates, we translate the medium past them by one lattice spacing every $1/u$ sweeps. A rigid translation preserves the bulk Boltzmann weight, so only the plates drive the medium, and the medium a distance $x$ behind the leading plate has age $x/u$. The force on the trailing plate follows from the mean work per unit displacement needed to erase the arriving slice. For plates at rest the dependence of this local work on separation is set by the stress tensor and decays as $L^{-d}$, and the drift layer is what makes it read the energy deficit instead (\cref{em:general}). Its interaction part is obtained by subtracting the work on an isolated plate, which receives medium copied from an independent equilibrium reservoir instead of from a leading plate. The largest boxes have $1281\times256^2$ sites, and the transverse size of $256$ exceeds six correlation lengths at all ages used in the fits, $t\le1024$ sweeps. The homogeneous quench uses $96$ independent $256^3$ lattices started from $s\equiv0$. The wake and the quench agree within $3\%$ beyond $t\approx40$ sweeps at $u=1/2$ and $1$, and beyond $t\approx90$ at $u=1/4$, where the window $ut\gg\xi(t)$ opens later. \textbf{For $64\le L/u\le1024$ the force is proportional to the quench deficit}, $\Ptr=\mathcal C_u\,\delta\varepsilon(L/u)$, with $\mathcal C_1=0.202(4)$ and $\mathcal C_{1/2}=0.139(3)$, nonuniversal constants of a drift layer of lattice width, and an intercept consistent with zero.

\emsec{em:gap}{Spectral gap}%
Between hard plates the substitution $\phi=\ee^{ux/2D}\psi$ maps the drift generator of \cref{eq:model} onto a Hermitian operator, so every response mode decays at least at the rate $u^2/4D$, uniformly in $L$ and even at criticality (\cref{sec:S-spectrum}). As in the non-Hermitian skin effect~\cite{Yao2018,Qin2024,Shen2025}, the modes accumulate at the trailing plate. The substitution is, however, exponentially ill-conditioned. Its condition number $\ee^{uL/2D}$ weakens the spectral bound on the response to $\ee^{uL/2D}\ee^{-u^2t/4D}$, which exceeds unity until $t=2L/u$, \textbf{beyond the ages that set the trailing force}.

\emsec{em:nematic}{Nematic readout}%
Director fluctuations relax with diffusivities between about $30$ and $600~\mu$m$^2$/s in 5CB~\cite{Majumdar2011,Skarp1980}. An electric field $E$ along the director of a material with positive dielectric anisotropy $\Delta\epsilon$ gives them the coherence length $\xi_E=(K/\epsilon_0\Delta\epsilon E^2)^{1/2}$ and erases them in place, so a slab of field is a thick plate in the sense of \cref{em:protocol}. \Cref{eq:em-identity} holds for any anisotropy, backflow, anchoring, and linear optical weighting (\cref{sec:S-nematic}). \textbf{It hence relates two measured quantities without adjustable parameters.}

\textit{Optical reading.} The optical signal must reach the slow modes. In a planar cell at normal incidence the first-order signal selects modes that vary through the depth on the optical scale $1/k_0\Delta n$, where $k_0$ is the vacuum wave number and $\Delta n=n_e-n_o$ the birefringence, and these modes recover within milliseconds. We therefore propose a homeotropic 5CB cell, crossed by collimated light of $546$~nm at $12^\circ$ in the plane of the stripes and read in balanced phase quadrature, which makes the signal linear in the depth-averaged director tilt [\cref{fig:nematic}(a)]. The slab edges need care. At sharp edges the fringe fields tilt the mean director by $14^\circ$--$21^\circ$ in the readout window, which in a $50~\mu$m cell biases the deficit by up to $0.6$ (\cref{sec:S-nematic}). In a cell of thickness $h=20~\mu$m with in-cell stripes of $5~\mu$m pitch, switched in sequence, that carry $0.21$~V/$\mu$m rms over $140~\mu$m with $20~\mu$m raised-cosine voltage ramps at both ends, the mean tilt $75~\mu$m behind the slab is only about $2^\circ$. The speeds $u=0.5$, $1$, and $2$~mm/s are read at $q_y=0.12$, $0.14$, and $0.20~\mu$m$^{-1}$ with a Gaussian window of power width $15~\mu$m, triggered at mid-dwell. Ages count from the trailing half-voltage edge, $10~\mu$m inside the electrodes, which the layout fixes before any data are taken. At $1$~mm/s the deficit $75~\mu$m behind the electrodes is $0.364$, the field-pulse comparator $0.362$, and $f_{\rm eq}$ $0.389$, and the simulated measurement of \cref{fig:nematic}(b), which includes finite records, camera noise, and the subtraction of the noise floor, gives $0.366\pm0.009$. Beyond $35~\mu$m the wake follows the pulse within $0.025$ at all three speeds and $f_{\rm eq}$ within $0.03$ up to $1$~mm/s. At $2$~mm/s the shorter dwell leaves more of the fluctuations, and $f_{\rm eq}$ exceeds the deficit by up to $0.07$.
\onecolumngrid
\clearpage
\let\addcontentsline\savedaddcontentsline
\makeatletter
\let\l@subsection\@gobble@tw@
\renewcommand{\p@subsection}{}
\def\l@f@section{\addpenalty{\@secpenalty}\addvspace{1\p@ plus\p@}}
\makeatother
\setcounter{equation}{0}
\setcounter{section}{0}
\setcounter{figure}{0}
\setcounter{table}{0}
\renewcommand{\theequation}{S\arabic{equation}}
\renewcommand{\thesection}{S\arabic{section}}
\renewcommand{\thefigure}{S\arabic{figure}}
\renewcommand{\thetable}{S\arabic{table}}
\renewcommand{\theHequation}{S\arabic{equation}}
\renewcommand{\theHsection}{S\arabic{section}}
\renewcommand{\theHfigure}{S\arabic{figure}}
\renewcommand{\theHtable}{S\arabic{table}}
\setcounter{secnumdepth}{2}
\setcounter{tocdepth}{1}
\begin{center}
{\large\textbf{Supplemental Material for ``\papertitle''}}\\[4pt]
Yiyang Liu$^{1}$, Ruizhe Shen$^{1}$, and Xianquan Yan$^{1,2}$\\[4pt]
\textit{$^{1}$Department of Physics, National University of Singapore, Singapore 117551}\\
\textit{$^{2}$Department of Computer Science, National University of Singapore, Singapore 117417}
\end{center}

\noindent This Supplemental Material covers:
\begin{itemize}\setlength{\itemsep}{0pt}\setlength{\parsep}{0pt}\setlength{\parskip}{0pt}
\item the definition of the force and of the interaction (\cref{sec:S-force});
\item the exact Gaussian solution, the trailing-plate law, the range, the leading plate, and imperfect plates (\cref{sec:S-exact,sec:S-age,sec:S-range,sec:S-lead,sec:S-soft});
\item the energy-operator expansion behind \cref{eq:general} and the large-$N$ crossover (\cref{sec:S-scaling,sec:S-largeN});
\item the Ising-class simulations (\cref{sec:S-ising});
\item the nematic model, the deficit--correlation identity, and the computation of the optical predictions of \cref{fig:nematic} (\cref{sec:S-nematic});
\item the spectrum of the confined medium and the numerical evaluation of the exact results (\cref{sec:S-spectrum,sec:S-numerics}).
\end{itemize}
{\let\clearpage\relax\tableofcontents}

\section{Force on a plate and definition of the interaction}
\label{sec:S-force}
This section defines the mechanical observable behind every force in the main text and the subtraction that isolates the interaction between the plates. The field lives in the whole medium, and the two plates are external pinning potentials at positions $X_0$ (leading) and $X_1$ (trailing),
\begin{equation}
 H[\phi;X_0,X_1]=\frac K2\int\dd^dr\,\bigl[(\nabla\phi)^2+m^2\phi^2\bigr]+\frac12\sum_{j=0,1}c_j\int\dd^{d-1}r_\parallel\,\phi(X_j,\bm r_\parallel)^2 .
 \label{eq:S-energy}
\end{equation}
The plates move together with velocity $-u\hat{\bm x}$ through the medium at rest. In their frame, $X_0=0$ and $X_1=L$, and the field obeys
\begin{equation}
 \partial_t\phi=D\nabla^2\phi-u\partial_x\phi-Dm^2\phi-\Gamma\sum_jc_j\,\delta(x-X_j)\,\phi+\eta,\qquad D=\Gamma K,
 \label{eq:S-dynamics}
\end{equation}
with $\avg{\eta(\bm r,t)\eta(\bm r',t')}=2\Gamma T\delta^{(d)}(\bm r-\bm r')\delta(t-t')$. Translating a potential rather than a solid body produces the drift without any flow through a surface. Momentum is exchanged with the apparatus that maintains the motion and with the dissipative medium.

\textbf{The force on plate $j$ is the average of $-\partial H/\partial X_j$ at fixed field configuration}~\cite{Dean2010,Bitbol2011}. This definition applies to an external potential and fixes the meaning of the force away from equilibrium. For a narrow symmetric potential
\begin{equation}
 f_j=-c_j\avg{\phi(X_j)\,\overline{\partial_x\phi}(X_j)},
 \label{eq:S-softforce}
\end{equation}
where the bar denotes the mean of the two one-sided derivatives. Integrating \cref{eq:S-dynamics} across the plate gives the jump $D[\partial_x\phi]_{X_j^-}^{X_j^+}=\Gamma c_j\phi(X_j)$. In the hard limit $c_j\to\infty$ one has $\phi(X_j)\to0$, and the force becomes the difference of the normal stresses on the two faces,
\begin{equation}
 f_j=\frac K2\Bigl[\avg{(\partial_x\phi)^2}_{X_j^-}-\avg{(\partial_x\phi)^2}_{X_j^+}\Bigr].
 \label{eq:S-hardforce}
\end{equation}
The limit is taken with a common short-distance regulator for all configurations compared below.

The drag on an isolated moving plate~\cite{Demery2011} does not depend on the partner. The interaction is the change of a plate's load when its partner is inserted at the same speed, temperature, and pinning strength. For hard plates the field outside the pair is decoupled from the field between them, and only the inner faces therefore change. With $\delta\sigma_j=(K/2)\bigl[\avg{(\partial_x\phi)^2}_{\text{pair},j}-\avg{(\partial_x\phi)^2}_{\text{single},j}\bigr]$ evaluated on the inner face of plate $j$,
\begin{equation}
 f_{\rm lead}^{\rm int}=-\delta\sigma_0\,\hat{\bm x}\equiv\Pld\,\hat{\bm x},\qquad
 f_{\rm trail}^{\rm int}=\delta\sigma_1\,\hat{\bm x}\equiv-\Ptr\,\hat{\bm x}.
 \label{eq:S-signs}
\end{equation}
Positive $\Pld$ and $\Ptr$ denote attraction toward the partner. The isolated-plate drag contains local short-distance contributions, which cancel in $\delta\sigma_j$, and the interaction has a finite continuum limit for $d>2$ at criticality.

\section{Exact Gaussian force at all separations and speeds}
\label{sec:S-exact}
This section gives the exact interaction force of the Gaussian theory at all separations and speeds, which underlies \cref{fig:gaussian}(a) and the asymptotic laws of \cref{eq:clock,eq:gaussian}. Fourier transform in time and in the $d-1$ directions parallel to the plates, write $q=|\bm q|$, and set
\begin{equation}
 k_u=\frac{u}{2D},\qquad \kappa=\sqrt{q^2+m^2+k_u^2-\frac{\ii\omega}{D}},\qquad \Re\kappa>0 .
 \label{eq:S-kappa}
\end{equation}
The similarity transformation $\phi=\ee^{k_ux}\psi$ maps the interval problem onto a Dirichlet Helmholtz problem. The normal derivative of the response at the trailing (outflow) wall, for a source a distance $x_{\rm s}$ upstream, is
\begin{equation}
 h_L(x_{\rm s})=-\frac{\ee^{k_ux_{\rm s}}}{D}\,\frac{\ee^{-\kappa x_{\rm s}}-\ee^{-\kappa(2L-x_{\rm s})}}{1-\ee^{-2\kappa L}},\quad 0<x_{\rm s}<L,\qquad
 h_\infty(x_{\rm s})=-\frac{\ee^{(k_u-\kappa)x_{\rm s}}}{D},\quad x_{\rm s}>0,
 \label{eq:S-kernels}
\end{equation}
for the pair and for an isolated plate. The inner face of the leading plate follows by replacing $k_u$ with $-k_u$ in the prefactor. The noise covariance gives the inner-face stress change
\begin{equation}
 \delta\sigma=\Gamma TK\int\frac{\dd\omega}{2\pi}\int\frac{\dd^{d-1}q}{(2\pi)^{d-1}}
 \left[\int_0^L|h_L(x_{\rm s})|^2\dd x_{\rm s}-\int_0^\infty|h_\infty(x_{\rm s})|^2\dd x_{\rm s}\right].
 \label{eq:S-exactforce}
\end{equation}

The source integrals are elementary. Define $\kappa_{\rm r}=\Re\kappa$, $\kappa_{\rm i}=\Im\kappa$, the signed drift wave numbers $k_u^{(1)}=k_u$ and $k_u^{(0)}=-k_u$ for the trailing ($j=1$) and leading ($j=0$) plates, $\alpha_\mp=2(\kappa_{\rm r}\mp k_u^{(j)})$, $\mathcal R=\ee^{-2\kappa L}$, and $\mathcal E=\ee^{-\alpha_-L}$. The bracket in \cref{eq:S-exactforce}, multiplied by $D^2$, is
\begin{equation}
 \mathcal I_j=\frac{(-\mathcal E+2\Re\mathcal R-|\mathcal R|^2)/\alpha_-+(\mathcal E-|\mathcal R|^2)/\alpha_+-2\Re\bigl[(\mathcal E-\mathcal R^*)/(2k_u^{(j)}-2\ii\kappa_{\rm i})\bigr]}{|1-\mathcal R|^2},
 \label{eq:S-subtraction}
\end{equation}
with removable zeros understood by continuity. \textbf{Every term that survives the subtraction either propagates to the second plate or originates beyond it.} Large $q$ and large $|\omega|$ are therefore exponentially suppressed, and no ultraviolet divergences have to be cancelled. In three dimensions $\delta\sigma_j=(T/D)\int_0^\infty q\,\dd q\int_0^\infty\dd\omega\,\mathcal I_j/(2\pi^2)$.

At $u=0$ fluctuation-dissipation gives $C=(T/K)(-\nabla^2+m^2)^{-1}$ on the interval, and at criticality \cref{eq:S-exactforce} reproduces the equilibrium Dirichlet result
\begin{equation}
 \Pld=\Ptr=\frac{(d-1)\,T\,\Gamma(d/2)\,\zeta(d)}{(4\pi)^{d/2}L^d},\qquad \Pi^{(d=3)}_{\rm eq}=\frac{T\zeta(3)}{8\pi L^3},
 \label{eq:S-equilibrium}
\end{equation}
with Euler's gamma function $\Gamma(d/2)$, an absolute normalization check against equilibrium Casimir theory~\cite{Dantchev2023}.

\section{Trailing plate: the force reads the variance deficit at age \texorpdfstring{$L/u$}{L/u}}
\label{sec:S-age}
This section derives \cref{eq:clock,eq:gaussian} from the exact solution and identifies the variance that the trailing plate reads. Let $u$ and $D$ be fixed and $L\to\infty$. The leading part of \cref{eq:S-subtraction} for the trailing wall comes from $q,\omega\propto L^{-1/2}$, where $\mathcal R$ is exponentially small and
\begin{equation}
 \mathcal I_1=-\frac{\ee^{-2(\Re\kappa-k_u)L}}{2(\Re\kappa-k_u)}\,[1+O(\Pe^{-1})],\qquad
 2(\Re\kappa-k_u)=\frac{q^2+m^2}{k_u}+\frac{\omega^2}{4D^2k_u^3}+O\bigl((q^2+m^2)^2,(q^2+m^2)\omega^2,\omega^4\bigr).
 \label{eq:S-leading}
\end{equation}
The remaining region of the integral is bounded by the exponential factors in \cref{eq:S-subtraction}. \textbf{The identity $\ee^{-\alpha_-L}/\alpha_-=\int_L^\infty\ee^{-\alpha_-x_{\rm s}}\,\dd x_{\rm s}$ turns the separation into an age.} With $x_{\rm s}=ut$ the frequency and momentum integrals become Gaussian,
\begin{equation}
 \int\frac{\dd^{d-1}q}{(2\pi)^{d-1}}\frac{\dd\omega}{2\pi}\,\ee^{-x_{\rm s}[q^2/k_u+\omega^2/(4D^2k_u^3)]}=\frac{2Dk_u^{(d+2)/2}}{(4\pi x_{\rm s})^{d/2}},
 \label{eq:S-gauss}
\end{equation}
and at criticality
\begin{equation}
 \Ptr\simeq\frac K2\left(\frac uD\right)^2 2\Gamma T\int_{L/u}^\infty\frac{\dd t}{(8\pi Dt)^{d/2}}
 =\frac{T\,(u/D)^{(d+2)/2}}{(8\pi)^{d/2}(d/2-1)}\,L^{-(d-2)/2},\qquad d>2 .
 \label{eq:S-trail}
\end{equation}
The case $d=3$ is \cref{eq:gaussian}. The restriction $d>2$ reflects the drag on an isolated plate, which is infrared divergent at criticality for $d\le2$.

The physical content is that of \cref{eq:clock}. A long-wavelength field arriving at the trailing plate must vanish within the drift layer, hence $\partial_x\phi\simeq-\phi/\ell_u$ there. The trailing plate thus converts the variance of the arriving medium into stress with the coefficient $K/2\ell_u^2$. Mode by mode, the variance still missing a time $t$ after a quench to $\phi=0$ is
\begin{equation}
 \delta C(t)=\int\frac{\dd^dk}{(2\pi)^d}\,\frac{T}{K k^2}\,\ee^{-2Dk^2t}=2\Gamma T\int_t^\infty\frac{\dd t'}{(8\pi Dt')^{d/2}} ,
 \label{eq:S-modes}
\end{equation}
because a mode of wave number $k$ recovers its equilibrium variance $T/Kk^2$ at the rate $2Dk^2$. At age $L/u$ all modes with $k\lesssim(DL/u)^{-1/2}$ are still missing, which sets the recovery length $\sqrt{DL/u}$ quoted in \cref{em:protocol}.

\textbf{The wake of an isolated plate is a critical quench.} Behind an isolated moving plate at $x=0$, the medium streaming toward $x>0$, the longitudinal response is the drifted half-line heat kernel with an absorbing image. Integrating its square over sources in $x>0$ gives the exact variance deficit at distance $x$,
\begin{equation}
 \delta C_{\rm wake}(x)=2\Gamma T\int_0^\infty\frac{1-\mathcal N(x,t')}{(8\pi Dt')^{d/2}}\,\dd t',\qquad
 \mathcal N=\tfrac12\erfc\frac{ut'-x}{\sqrt{2Dt'}}+\tfrac12\ee^{2ux/D}\erfc\frac{ut'+x}{\sqrt{2Dt'}}-\ee^{ux/D-x^2/2Dt'}\erfc\sqrt{\frac{u^2t'}{2D}},
 \label{eq:S-wake}
\end{equation}
where $\mathcal N(x,t')$ is the fraction of the squared response of age $t'$ that originates downstream of the plate. At $u=0$ this reduces to the equilibrium image deficit. The ratio of \cref{eq:S-wake} to the homogeneous-quench deficit $\delta C(x/u)$ depends only on the local P\'eclet number $\Pe_x=ux/D$ and approaches one,
\begin{equation}
 \frac{\delta C_{\rm wake}(x)}{\delta C(x/u)}=1+\frac{(d/2-1)(d/2+2)}{2\Pe_x}+O(\Pe_x^{-2}),
 \label{eq:S-wakeratio}
\end{equation}
which is $1+7/(8\,\Pe_x)$ in three dimensions. The same holds for the force. The exact trailing force of \cref{sec:S-exact} approaches \cref{eq:clock} as
\begin{equation}
 \frac{\Ptr}{(K/2\ell_u^2)\,\delta C(L/u)}=1+\frac{53}{24\,\Pe}+O(\Pe^{-2})\qquad(d=3),
 \label{eq:S-forceratio}
\end{equation}
obtained from a one-dimensional representation of \cref{eq:S-exactforce} that drops only round trips against the drift, which are exponentially small. This collapse underlies \cref{fig:gaussian}(b).

\textbf{A static plate reads the stress.} Consider instead a static hard wall in a medium quenched to criticality from $\phi=0$. The deficit of its one-sided stress is
\begin{equation}
 \delta\sigma_{\rm static}(t)=T\int\frac{\dd^dk}{(2\pi)^d}\,\frac{k_x^2}{k^2}\,\ee^{-2Dk^2t}=\frac{T}{d\,(8\pi Dt)^{d/2}} .
 \label{eq:S-static}
\end{equation}
The two derivatives in the stress act on the recovering long-wavelength field and give $t^{-d/2}$, the late-time law of the force between static plates after a quench~\cite{Dean2010}. The moving plate replaces these derivatives by $\ell_u^{-2}$ and reads $(K/2\ell_u^2)\,\delta C(t)\propto t^{-(d-2)/2}$. The two walls thus couple to operators of dimension $d$ and $d-2$, the Gaussian instance of \cref{sec:S-scaling}.

\section{Away from criticality: the range \texorpdfstring{$u\xi^2/2D$}{u xi\textasciicircum 2/2D}}
\label{sec:S-range}
This section supports \cref{eq:mass} and the range $\ell_{\rm F}\simeq u\xi^2/2D$. For $m>0$ the integrand of \cref{eq:S-trail} acquires the factor $\ee^{-2Dm^2t}$, the decay of noise of age $t$ in a medium with correlation length $\xi=1/m$. Taking $m\to0$ with $y=2Dm^2L/u$ fixed,
\begin{equation}
 \frac{\Ptr(m)}{\Ptr(0)}\longrightarrow\Psi_d(y)=\Bigl(\frac d2-1\Bigr)\int_1^\infty \theta^{-d/2}\ee^{-y\theta}\,\dd\theta,\qquad
 \Psi_3(y)=\ee^{-y}-\sqrt{\pi y}\,\erfc\sqrt y .
 \label{eq:S-Psi}
\end{equation}
$\Psi_3$ equals one at $y=0$ and decays as $\ee^{-y}/(2y)$. At any speed the slowest spatial decay rate of the exact integrand is
\begin{equation}
 \ell_{\rm F}^{-1}=2\left[\sqrt{m^2+\frac{u^2}{4D^2}}-\frac{u}{2D}\right],
 \label{eq:S-range}
\end{equation}
which interpolates between the equilibrium range $\xi/2$ at $u=0$ and $\ell_{\rm F}\simeq u\xi^2/2D$ for $u\xi/D\gg1$. Rationalized, \cref{eq:S-range} reads
\begin{equation}
 \frac{\ell_{\rm F}}{\xi}=\frac14\left[\sqrt{\left(\frac{u\xi}{D}\right)^2+4}+\frac{u\xi}{D}\right],
 \label{eq:S-rangeratio}
\end{equation}
which equals $1/2$ at $u=0$ and approaches $u\xi/2D+D/(2u\xi)$ for $u\xi/D\gg1$. \textbf{The relaxation time $\xi^2/2D$ of the variance at the scale $\xi$, multiplied by the speed, becomes the reach of the force.}

\section{Leading plate: an exponentially weak force}
\label{sec:S-lead}
This section derives the exponentially small leading-plate force of \cref{eq:gaussian} and the attractive sign of both forces. A real-time representation makes both properties transparent. Set $L=D=1$ temporarily. For a source at distance $x_{\rm s}$ from the leading plate, the half-space derivative kernel is
\begin{equation}
 h_0(x_{\rm s},t)=\frac{x_{\rm s}}{t\sqrt{4\pi t}}\exp\!\left[-\frac{(x_{\rm s}+ut)^2}{4t}\right],
 \label{eq:S-upkernel}
\end{equation}
and the interval kernel replaces its numerator by the image sum
\begin{equation}
 \ee^{-ux_{\rm s}/2-u^2t/4}\sum_{n\in\mathbb Z}(x_{\rm s}+2n)\,\ee^{-(x_{\rm s}+2n)^2/(4t)} .
 \label{eq:S-images}
\end{equation}
The transverse noise integral contributes $(8\pi t)^{-(d-1)/2}$. \textbf{An additional absorbing boundary can only reduce the positive heat kernel and its inward derivative}. Hence $0\le h_L\le h_0$ and both interaction forces are attractive for either direction of the drift.

For large $u$ the leading contribution is the interference of the direct term with the $n=\pm1$ images. Its saddle lies at source distance $x_{\rm s}=O(u^{-1})$ and age $t\simeq\sqrt2/u$. With $x_{\rm s}=\tilde x/u$ and $t=\tilde t/u$ the stress deficit becomes
\begin{equation}
 -\frac{8T\,u^{(d-1)/2}}{4\pi(8\pi)^{(d-1)/2}}\int_{\Omega_*}\dd\tilde t\,\tilde t^{-(d+5)/2}\ee^{-u(\tilde t/2+1/\tilde t)}\int_0^\infty\dd\tilde x\,\tilde x\,\ee^{-\tilde x}\sinh(\tilde x/\tilde t),
 \label{eq:S-saddle}
\end{equation}
where $\Omega_*$ is a fixed neighborhood of $\sqrt2$ inside $(1,\infty)$. For the nearest-image cross term the action is
\begin{equation}
 \mathcal A(x_{\rm s},\tilde t)=x_{\rm s}+\frac{\tilde t}2+\frac{(x_{\rm s}-1)^2+1}{2\tilde t},\qquad 0\le x_{\rm s}\le1,
 \label{eq:S-action}
\end{equation}
with global minimum $\sqrt2$ at $x_{\rm s}=0$, $\tilde t=\sqrt2$. On $\tilde t\le1$ its minimum is $3/2$, and the rest of the complement of $\Omega_*$ is separated from $\sqrt2$ by a positive action difference, so these regions are exponentially subleading, as are the reflected square and the source tail. Near the saddle the inner integral equals $2\tilde t^3/(\tilde t^2-1)^2$ and $(\tilde t/2+1/\tilde t)''=1/\sqrt2$. Restoring units,
\begin{equation}
 \Pld\simeq\frac{T}{L^d}\,\frac{2^{(18-7d)/4}}{\pi^{d/2}}\,\Pe^{(d-2)/2}\,\ee^{-\sqrt2\,\Pe}.
 \label{eq:S-lead}
\end{equation}
The factor $\sqrt2$ reflects the two response paths that enter a variance, each of which has to work against the drift.

\section{Imperfect plates rescale the force but keep its exponent}
\label{sec:S-soft}
This section shows, for the Gaussian theory, that finite pinning rescales the trailing force without changing its exponent, as used in \cref{em:protocol}. At zero momentum and frequency a plate of strength $c$ transmits a uniform incident field with amplitude
\begin{equation}
 \mathcal T=\frac{u}{u+\Gamma c}.
 \label{eq:S-transmission}
\end{equation}
Indeed, $D\phi''-u\phi'-\Gamma c\,\delta(x)\phi=0$ with incident amplitude $\phi_{\rm in}$ is solved by $\phi=\phi_{\rm in}[1+(\mathcal T-1)\ee^{ux/D}]$ on the incoming side and $\phi=\mathcal T\phi_{\rm in}$ on the outgoing side, and continuity together with the derivative jump gives \cref{eq:S-transmission}. \Cref{eq:S-softforce} then yields the force $(K/2)(u/D)^2(1-\mathcal T)^2\phi_{\rm in}^2$. With $\mathcal T_{\rm lead}$ and $\mathcal T_{\rm trail}$ the transmissions of the two plates, the leading plate removes a fraction $1-\mathcal T_{\rm lead}^2$ of the old long-wavelength variance, and the trailing plate converts the missing variance into force with the factor $(1-\mathcal T_{\rm trail})^2$ relative to a hard plate. Hence, at fixed positive pinning strengths and large $L$,
\begin{equation}
 \Ptr^{\rm soft}\simeq(1-\mathcal T_{\rm lead}^2)(1-\mathcal T_{\rm trail})^2\,\Ptr^{\rm hard}.
 \label{eq:S-softlaw}
\end{equation}
Multiple reflections require propagation against the drift and are exponentially suppressed, and fluctuations generated at the leading plate itself have shorter age tails than the removed critical variance. In terms of the extrapolation length $\ell_{\rm ex}=K/c$, $\mathcal T=\ell_{\rm ex}/(\ell_{\rm ex}+\ell_u)$, and a plate thus acts as hard when $\ell_{\rm ex}\ll\ell_u$.

\textbf{Thick field slabs.} A field that suppresses the fluctuations in a slab $0<s<\ell_{\rm s}$ adds there the squared mass $1/\xi_E^2$, that is, the energy density $(K/2\xi_E^2)\phi^2$. With $k_-=[(\ell_u^{-2}+4\xi_E^{-2})^{1/2}-\ell_u^{-1}]/2$ and $k_+=\ell_u^{-1}+k_-$, a unit long-wavelength field arriving at the slab takes inside it the stationary profile $\phi_1\ee^{-k_-s}+\phi_2\ee^{k_+(s-\ell_{\rm s})}$, with $\phi_1=\ell_u^{-1}/\{k_+[1-(k_-/k_+)^2\ee^{-(k_++k_-)\ell_{\rm s}}]\}$ and $\phi_2=(k_-/k_+)\phi_1\ee^{-k_-\ell_{\rm s}}$. The field gradients at the two faces convert the arriving variance into force with the coefficient $\mathcal C_u^{\rm slab}=K(P^2-\mathcal T^2)/2\xi_E^2$, where $P$ and $\mathcal T$ are the profile at the entrance and the exit. For a thick slab, $k_-\ell_{\rm s}\gg1$,
\begin{equation}
 \mathcal C_u^{\rm slab}=\frac{2K}{\bigl(\xi_E+\sqrt{\xi_E^2+4\ell_u^2}\bigr)^2},
 \label{eq:S-thickslab}
\end{equation}
which is the hard-plate coefficient $K/2\ell_u^2$ for $\xi_E\ll\ell_u$ and $K/2\xi_E^2$ for $\xi_E\gg\ell_u$. \textbf{A field slab thus rescales the trailing force by $\mathcal C_u^{\rm slab}/(K/2\ell_u^2)$, and a leading slab multiplies the variance deficit by $1-\mathcal T_{\rm lead}^2$, both without changing the exponent.} The exact stochastic resolvent of a thick slab, including the thermal noise inside it, agrees with this matching to within $10\%$ for $\Pe\ge300$.

\begin{figure}[h]
\includegraphics{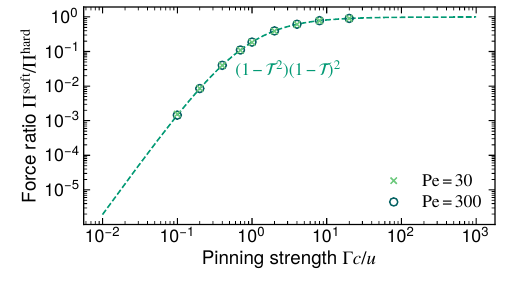}
\caption{\textbf{Imperfect plates rescale the trailing force.} At large separation finite pinning multiplies the force by a factor that depends on $\Gamma c/u$ alone. Exact trailing force of the three-dimensional Gaussian field at criticality ($m=0$) for equal pinning strengths $c$ at both plates, divided by its hard-plate value, at $\Pe=30$ (light-green crosses) and $\Pe=300$ (dark-teal circles), and the large-$L$ law $(1-\mathcal T^2)(1-\mathcal T)^2$ with $\mathcal T=u/(u+\Gamma c)$ of \cref{eq:S-softlaw} (dashed).}
\label{fig:S-soft}
\end{figure}

The exact two-plate response for finite pinning is a rank-two resolvent. With the free response $\mathcal G_0(x)=\ee^{k_ux-\kappa|x|}/(2D\kappa)$, $B_{ij}=\mathcal G_0(X_i-X_j)$, and $V_{ij}=\Gamma c_i\delta_{ij}$,
\begin{equation}
 \mathcal G(x,x_{\rm s})=\mathcal G_0(x-x_{\rm s})-\sum_{i,j}\mathcal G_0(x-X_i)\bigl[(I+VB)^{-1}V\bigr]_{ij}\mathcal G_0(X_j-x_{\rm s}).
 \label{eq:S-softresolvent}
\end{equation}
Its noise covariance $2\Gamma T\int\mathcal G(x,x_{\rm s})\mathcal G^*(x',x_{\rm s})\,\dd x_{\rm s}$ determines \cref{eq:S-softforce} through a symmetric derivative in $x'$, and the source integral is analytic. The isolated-plate term is subtracted before the frequency and momentum integrals. \Cref{fig:S-soft} shows that the exact force approaches \cref{eq:S-softlaw} for all pinning strengths.

\section{General law: the trailing plate reads the energy deficit}
\label{sec:S-scaling}
This section derives the general law, \cref{eq:general}, and the conditions under which it holds. Write $t_L=L/u$ for the age of the medium arriving at the trailing plate and $\xi(t)\propto t^{1/z}$ for the correlation length of a critical quench at age $t$. The law holds in the window
\begin{equation}
 \ell_u\ll\xi(t_L)\ll ut_L=L .
 \label{eq:S-window}
\end{equation}

\textit{The leading plate prepares a critical quench.} Under dynamic rescaling, lengths by $b$ and times by $b^z$, the plate speed becomes $b^{z-1}u$. For $z>1$ the plate crosses each correlation volume in a time that is negligible compared with the relaxation time of that volume. Behind the plate the medium therefore starts from the state the plate leaves, zero field with short-range correlations. In the theory of critical relaxation such an initial condition acts as a boundary in time that flows to the fixed point of a disordered initial state~\cite{Janssen1989,Calabrese2005,Li2026}. The medium at age $t$ lies a distance $ut$ behind the leading plate. The second inequality in \cref{eq:S-window} places it far beyond the range $\xi(t)$ over which the spatial boundary is felt, and it thus recovers as a homogeneous bulk after a quench. Local observables then approach equilibrium as $t^{-x_O/z}$, with $x_O$ the scaling dimension. For the energy density this is the recovery law $\delta\varepsilon(t)\propto t^{-\xe/z}$ with $\xe=d-1/\nu$~\cite{Fisher1976,Nam2008,Agrawal2026}.

\textit{The trailing plate reads the energy operator.} The stress on the inner face of the trailing plate is a local functional of the field within its drift layer of width $\ell_u$. By the first inequality in \cref{eq:S-window} the arriving medium is smooth on this scale, and the departure of the wall stress from its value $\sigma_0$ for an isolated plate in equilibrium medium can be expanded in local operators of the arriving medium,
\begin{equation}
 \avg{\sigma_{\rm wall}}-\sigma_0=\mathcal C\,\ell_u^{\xe-d}\bigl(\avg{\varepsilon}_{\rm arr}-\avg{\varepsilon}_{\rm eq}\bigr)+\dots ,
 \label{eq:S-ope}
\end{equation}
where the dots denote operators of higher dimension. Because plates that suppress the field act symmetrically under $\phi\to-\phi$, and under rotations of an $N$-component field, the stress functional is even and the order parameter $\phi$ has no coefficient. The leading even singlet is the energy operator. Since the interaction compares the pair with an isolated plate, whose arriving medium is in equilibrium, \cref{eq:S-ope} gives \cref{eq:general},
\begin{equation}
 \Ptr=\mathcal C_u\,\delta\varepsilon(t_L)\bigl[1+o(1)\bigr]\propto L^{-(d-1/\nu)/z},\qquad \mathcal C_u=\mathcal C\,\ell_u^{\xe-d},
 \label{eq:S-general}
\end{equation}
with the sign convention of \cref{eq:S-signs}. The expansion applies to plates that reset the field to a symmetric short-range state, with a drift layer of finite width and no additional slow boundary modes, and its content is a nonzero coefficient $\mathcal C$, as found in the Gaussian and large-$N$ solutions and in the Ising simulation. The coefficient depends on the speed and on the structure of the drift layer but not on the separation. Here $\ell_u$ denotes the layer width, at which drift balances relaxation. It equals $D/u$ for diffusive relaxation. For $z\neq2$ it scales as $(D_z/u)^{1/(z-1)}$ with $D_z$ the kinetic coefficient of the relaxation rate $D_zk^z$, and for a layer of microscopic width $\mathcal C_u$ is a nonuniversal constant. Under these conditions the exponent of $L$ is fixed by the bulk static and dynamic universality classes. \textbf{The stress tensor itself has dimension $d$, which is why static plates read a faster recovery}, $t^{-d/z}$, for which \cref{fig:gaussian}(b) shows the Gaussian case $t^{-d/2}$~\cite{Dean2010}.

Both exact solutions satisfy \cref{eq:S-general}. For the Gaussian field $\varepsilon=\phi^2$, $\xe=d-2$, and $\mathcal C_u=K/2\ell_u^2$, which is \cref{eq:S-trail}. For the large-$N$ field the coefficient retains its Gaussian value in the weak-coupling limit and the energy deficit follows the interacting recovery law (\cref{sec:S-largeN}). Away from criticality $\delta\varepsilon(t)$ is cut off at the relaxation time $\tau_\xi\propto\xi^z$, and in the advective regime $u\tau_\xi\gg\xi$ the range is $\ell_{\rm F}\propto u\xi^z$. The nonsingular background of the energy density stems from short-ranged modes that relax much faster than the critical ones, so the subtracted energy density follows the critical law~\cite{Panagopoulos2024,Bonati2025}, as the Ising quench of \cref{sec:S-ising} confirms.

\Cref{tab:S-exponents} lists the resulting exponents in three dimensions.
\begin{table}[h]
\caption{\textbf{Comoving plates read the dynamic class, and static plates do not.} Decay exponent $p$ of the interaction force, $\Pi\propto L^{-p}$, in three dimensions, for purely relaxational dynamics without a conservation law. Plates at rest give $p=d$ for every class, whereas comoving plates give $p=(d-1/\nu)/z$, which contains the dynamic exponent $z$.}
\label{tab:S-exponents}
\begin{ruledtabular}
\begin{tabular}{lcccc}
Medium & $\nu$ & $z$ & equilibrium plates, $p=d$ & comoving plates, $p=(d-1/\nu)/z$\\
\hline
Gaussian & $1/2$ & $2$ & $3$ & $1/2$ (exact)\\
Ising & $0.62997$~\cite{Chang2025} & $2.0245$~\cite{Hasenbusch2020} & $3$ & $0.698$ (simulated force $0.72(7)$ at $u=1$, \cref{sec:S-ising})\\
$O(N\to\infty)$ & $1$ & $2$ & $3$ & $1$ (exact)\\
\end{tabular}
\end{ruledtabular}
\end{table}

\section{Large \texorpdfstring{$N$}{N}: closed-form crossover and lattice wake}
\label{sec:S-largeN}
This section derives the interacting crossover of \cref{eq:Q} and documents the finite-coupling lattice calculation shown in \cref{fig:interacting}. Use units $D=\Gamma=T=K=1$ and the regulated energy
\begin{equation}
 H=\int\dd^3r\left[\frac12(\nabla\bm\phi)^2+\frac{m_c^2}{2}\bm\phi^2+\frac{g}{4N}(\bm\phi^2)^2\right],\qquad m_c^2=-gC_{\rm b},\qquad C_{\rm b}=\int_{\rm UV}\frac{\dd^3k}{(2\pi)^3k^2},
 \label{eq:S-largeN}
\end{equation}
with $C_{\rm b}$ the critical variance per component in the same ultraviolet regularization. At $N=\infty$ each component obeys the Gaussian dynamics with the self-consistent local mass term $m^2(x)=g[C(x,x)-C_{\rm b}]$.

\textit{Reduction to a homogeneous quench.} Take $g\to0$ with $g^2x/u$ fixed and positive. Critical fluctuations then have wave numbers of order $g$, variance of order $g$, and relaxation times of order $g^{-2}$. Follow the medium, rescale lengths by $g$ and times by $g^2$, and write $\Phi=g^{-1/2}\phi$ for the infrared field. In these variables the plate moves at speed $u/g$ and crosses any rescaled correlation volume in a time of order $g$, so the Dirichlet condition becomes a simultaneous zero-field initial condition. A packet of width $O(g^{-1})$ samples ages that differ by $O(g^{-1}/u)$, a vanishing fraction of its $O(g^{-2})$ recovery time, and the rescaled propagator converges to that of a homogeneous quench with the rescaled mass term $m^2/g^2$. The microscopic boundary layer contributes only a short-range initial covariance, subleading to the critical $k^{-2}$ covariance. For the variance deficit, split the momentum integral at $k_*$ with $g\ll k_*\ll1$. Above $k_*$ the locally equilibrated part contributes $O(g^2/k_*)=o(g)$. Below $k_*$, with $k=g\tilde k$, the subtracted integrand decays as $\tilde k^{-4}$ and the propagator limit can be taken. Hence
\begin{equation}
 C_{\rm b}-C(x,x)=C_{\rm b}-C_{\rm quench}(x/u)+o(g)
 \label{eq:S-wakequench}
\end{equation}
uniformly on compact intervals of $g^2x/u>0$.

\textit{The homogeneous quench.} For a quench from zero field define~\cite{Godreche2000} $G(t)=\exp[2\int_0^tm^2(t')\,\dd t']$ and $\mathcal K(t)=\int_{\rm UV}\dd^3k\,\ee^{-2k^2t}/(2\pi)^3$. The exact covariance is $C(t)=(2/G(t))\int_0^t\mathcal K(t-t')G(t')\,\dd t'$, and with $m^2=g(C-C_{\rm b})$ its Laplace transform in the variable $\lambda$ obeys
\begin{equation}
 \widetilde G(\lambda)=\frac{1}{\lambda+4g\bigl[\widetilde{\mathcal K}(0)-\widetilde{\mathcal K}(\lambda)\bigr]},\qquad
 \widetilde{\mathcal K}(0)-\widetilde{\mathcal K}(\lambda)\simeq\frac{\sqrt\lambda}{8\sqrt2\,\pi},
 \label{eq:S-volterra}
\end{equation}
In the limit $g\to0$, $t\to\infty$ at fixed $g\sqrt t$,
\begin{equation}
 G(t)\to\erfcx(w),\qquad
 C_{\rm b}-C(t)=\frac{\mathcal Q(w)}{4\sqrt2\,\pi^{3/2}\sqrt t},\qquad
 \mathcal Q(w)=\frac{1}{\erfcx(w)}-\sqrt\pi\,w,\qquad w=\frac{g\sqrt t}{2\sqrt2\,\pi}.
 \label{eq:S-erfcx}
\end{equation}
The prefactor is the Gaussian deficit, and $\mathcal Q$ contains the interaction. In this limit the outflow layer keeps its Gaussian conversion coefficient, with relative corrections of order $g$. Setting $t=L/u$ gives the force per component,
\begin{equation}
 \frac{\Ptr^{(N=\infty)}}{\Ptr^{(g=0)}}\longrightarrow\mathcal Q\!\left(\frac{g\sqrt{L/u}}{2\sqrt2\,\pi}\right),
 \label{eq:S-Q}
\end{equation}
with $\mathcal Q(0)=1$ and $\mathcal Q(w)\simeq\sqrt\pi/(2w)$. The large-$w$ form, taken after the crossover limit, gives $\Ptr\simeq u^3/(8gL)$ per component, the exponent $(d-1/\nu)/z=1$ of the large-$N$ fixed point.

\textit{Finite coupling on a lattice.} To follow the crossover to long separations, discretize $x$ with unit spacing and keep a transverse continuum $0\le q\le2$, for which $C_{\rm b}=\operatorname{arsinh}(1)/(2\pi)$. For each $q$ the stationary covariance solves $A_qC_q+C_qA_q^{\mathsf T}=-2I$ with $(A_q)_{jj}=-(2+q^2+m_j^2)$, $(A_q)_{j+1,j}=1+u/2$, $(A_q)_{j,j+1}=1-u/2$, and $m_j^2=g[\int_0^2q\,\dd q\,(C_q)_{jj}/2\pi-C_{\rm b}]$. At the strictly directed point $u=2$ the response is triangular, with eigenvalues $-(2+q^2+m_j^2)$, and the Lyapunov equation becomes the positive recurrence
\begin{equation}
 (4+m_i^2+m_j^2+2q^2)\,(C_q)_{ij}=2(C_q)_{i-1,j}+2(C_q)_{i,j-1}+2\delta_{ij},\qquad (C_q)_{0j}=(C_q)_{i0}=0,
 \label{eq:S-recurrence}
\end{equation}
solved along antidiagonals together with the mass self-consistency. The longitudinal diffusion coefficient remains $D=1$ at small wave number. The trailing plate has bond stress $C_{jj}/2$ on its incoming bond, and because the response is strictly directed this covariance does not depend on sites further downstream. An isolated plate therefore receives the bulk variance $C_{\rm b}$, and the interaction at separation $j$ is $\Pi_j=(C_{\rm b}-C_{jj})/2$, so one chain supplies all separations up to its length. The Gaussian reference is $(C_q^{(0)})_{jj}=\sum_{n=0}^{j-1}\binom{2n}{n}(2+q^2)^{-2n-1}$.

\begin{figure}[h]
\includegraphics{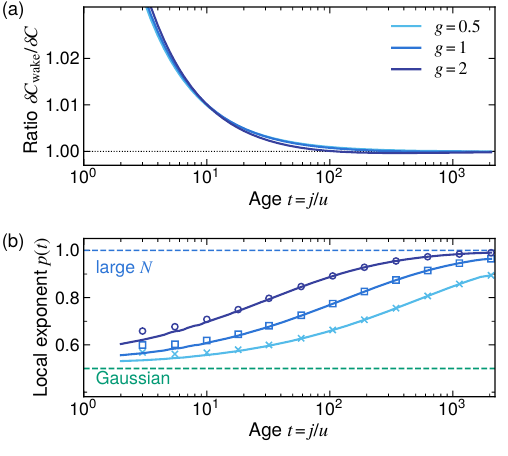}
\caption{\textbf{The stationary large-$N$ wake is a homogeneous quench.} Without adjustable parameters the wake deficit approaches the quench deficit at every coupling, and both share the crossover from the Gaussian exponent to the large-$N$ exponent. (a)~Ratio of the variance deficit of the stationary wake at site $j$ to that of the homogeneous lattice quench at age $t=j/u$, for $g=0.5$, $1$, and $2$ (light to dark blue). The dotted line marks unity. (b)~Local exponents of the wake (crosses, squares, circles) and of the quench (lines), which rise from the Gaussian $1/2$ (green dashed) toward the large-$N$ value $1$ (blue dashed). The earliest wake exponents exceed those of the quench while the ratio in (a) still decays.}
\label{fig:S-largeN}
\end{figure}

\textbf{At finite coupling the stationary wake approaches an independently computed homogeneous quench.} The quench on the same lattice has the mode relaxation rate $\gamma_{k,q}=2(1-\cos k)+q^2$, since the advective part $-2\ii\sin k$ cancels in a homogeneous equal-time covariance, and the same transverse cutoff. With $G(t)=\exp[2\int_0^tm^2(t')\,\dd t']$ and $m^2=g(C-C_{\rm b})$, the quench obeys $C(t)=(2/G)\int_0^tF(t-t')G(t')\,\dd t'$ with the kernel and transform
\begin{equation}
 F(t)=\ee^{-4t}I_0(4t)\,\frac{1-\ee^{-8t}}{8\pi t},\qquad
 \widetilde F(\lambda)=\frac{1}{8\pi}\left[\operatorname{arcosh}\frac{\lambda+12}{4}-\operatorname{arcosh}\frac{\lambda+4}{4}\right],
 \label{eq:S-latticekernel}
\end{equation}
and $\widetilde G=1/\{\lambda+4g[\widetilde F(0)-\widetilde F(\lambda)]\}$ as in \cref{eq:S-volterra}. For the couplings used, $\widetilde G$ is analytic except for a branch cut on $-16<\lambda<0$. Hence $G(t)=\int_0^{16}\ee^{-\mu t}\rho_g(\mu)\,\dd\mu$ with the positive spectral density $\rho_g(\mu)=-\pi^{-1}\Im\widetilde G(-\mu+\ii0)$, and
\begin{equation}
 C_{\rm b}-C(t)=\frac{\int_0^{16}\mu\,\ee^{-\mu t}\rho_g(\mu)\,\dd\mu}{2g\int_0^{16}\ee^{-\mu t}\rho_g(\mu)\,\dd\mu}
 =\frac{1}{4gt}\left[1-\frac{(2\sqrt2\pi/g-1/8)^2+1/48}{t}+O(t^{-2})\right].
 \label{eq:S-quenchdeficit}
\end{equation}
Because every term is positive, no cancellation enters the deficit. Comparing site $j$ of the stationary chain with the quench at age $t=j/u=j/2$, without any adjustable scale or age offset, the two deficits differ by $1.3\%$ at $t=8$, by $0.3\%$ at $t=32$, and by less than $0.02\%$ at $t=2048$ for $g=0.5$, $1$, and $2$. Their local exponents agree to better than $10^{-3}$ for $t\ge128$ and reach $0.894$, $0.964$, and $0.990$ at $t=2048$ [\cref{fig:interacting}(a,b) and \cref{fig:S-largeN}]. The order-parameter response between the plates stays gapped throughout, with gaps $1.97$, $1.95$, and $1.90$ above the bound of \cref{eq:S-Ngap}.

The quench deficit was checked by refining the spectral quadrature from 768 to 1536 nodes, by an independent high-precision inverse Laplace transform, and by direct integration of the mode equations $\partial_tC_{kq}=2-2[\gamma_{k,q}+m^2]C_{kq}$, which agree to $2\times10^{-11}$, $6\times10^{-12}$, and $1.5\times10^{-8}$ in relative terms.

The longest chains have 4096 sites with 96 Gauss--Legendre nodes in $q$ and an antidiagonal band $|i-j|\le906$. Increasing these to 128 nodes and a band of 1034 changes the integrated diagonal covariance by less than $5.5\times10^{-15}$, and the self-consistency residual is below $1.8\times10^{-10}$. An independent orthogonal-Schur solution of the Sylvester equation for 24 sites with a nonuniform mass agrees with \cref{eq:S-recurrence} to $5.6\times10^{-17}$. Tightening the self-consistency tolerance to $2\times10^{-12}$ changes the force by less than $8.8\times10^{-7}$ and the local exponent by less than $1.2\times10^{-5}$ for $16\le L\le4096$.

\section{Ising simulations: model, force measurement, and checks}
\label{sec:S-ising}
This section describes the simulations behind \cref{fig:concept,fig:interacting} and the checks that establish their accuracy.

\textit{Model and dynamics.} The improved Blume--Capel model on the simple cubic lattice has the dimensionless energy $H=-\beta\sum_{\langle ij\rangle}s_is_j+\Delta\sum_is_i^2$ with $s_i\in\{-1,0,1\}$, here at $\Delta=0.655$ and $\beta=\beta_c=0.387721735$, where leading corrections to scaling are suppressed~\cite{Hasenbusch2010}. Each site is updated by the heat bath
\begin{equation}
 P(s\,|\,\Sigma_i)=\frac{\exp(\beta s\Sigma_i-\Delta s^2)}{1+2\ee^{-\Delta}\cosh(\beta\Sigma_i)},\qquad \Sigma_i=\sum_{j\in\partial i}s_j ,
 \label{eq:S-heatbath}
\end{equation}
in checkerboard sweeps, which defines the time unit. This local dynamics is purely relaxational and conserves neither the order parameter nor the energy. Its dynamic exponent is $z=2.0245(15)$~\cite{Hasenbusch2020}. A plane of vacancies, $s=0$, decouples its neighbors and acts as a hard plate in the ordinary surface class.

\textit{Moving plates.} The simulation box has slices $x=0,\dots,L$ with plates at $x=0$ and $x=L$ and periodic transverse directions of size $L_\perp\times L_\perp$. In the frame of the plates the medium moves downstream. Every $1/u$ sweeps the field is translated by one slice. The slice arriving at $x=L-1$ is erased by the trailing plate, and the slice leaving the leading plate enters at $x=1$ with $s\equiv0$. The checkerboard parity is carried along with the field, and the procedure thus reproduces a plate pair moving upstream through a static lattice update by update. A rigid translation preserves the bulk Boltzmann weight, and only the plates drive the medium. The slice at $x$ has age $t=(x-1)/u$.

\textit{Force and its reference.} The force on the trailing plate follows from the work needed to erase the arriving slice. Per transverse site,
\begin{equation}
 W=\frac{1}{L_\perp^2}\avg{H(s_{L-1}\to0)-H}=\beta\avg{s_{L-1}(s_{L-2}+s_{L})+s_{L-1}\,s_{L-1}^{\parallel}}-\Delta\avg{s_{L-1}^2},
 \label{eq:S-work}
\end{equation}
where $s^\parallel$ denotes the in-plane neighbors with each bond counted once. Divided by the lattice spacing $a$, $W$ is the mean work per unit displacement that moves the plate, the lattice counterpart of the force $-\avg{\partial H/\partial X}$ for a plate that erases the medium in one step. Its microscopic details enter the coefficient $\mathcal C_u$ of \cref{eq:S-general}. The interaction force is then $\Ptr=(W_{\rm iso}-W)/a$, in units of $k_BT/a^3$, where $W_{\rm iso}$ is the work on an isolated plate.

\textit{The isolated-plate reference.} An isolated trailing plate must receive medium that has never been erased. The leading plate is therefore replaced by a boundary that copies consecutive slices of an independent periodic equilibrium reservoir, with the same cross section and length $8L_\perp$, into the box at the speed $u$ of the translation. The reservoir and the box draw identical random numbers at corresponding sites and half-sweeps, and the slice beyond this boundary is copied from the reservoir as well. Without a trailing plate the box therefore coincides with the reservoir after every update and translation step, and the medium entering it is in exact equilibrium. A critical slab of finite width carries a static shift of its energy. The reference work is therefore computed at $L_\perp=128$, $192$, and $256$ and extrapolated to infinite width with the static energy dimension. The extrapolated reference carries an uncertainty of $3.6\times10^{-4}$ at $u=1$ and $1.7\times10^{-4}$ at $u=1/2$, and this common uncertainty enters all fits below. References at $L=128$ and $L=512$ differ by $(-0.7\pm0.6)\times10^{-4}$ and $(-0.8\pm0.7)\times10^{-4}$ at the two speeds.

\begin{figure}[t]
\includegraphics{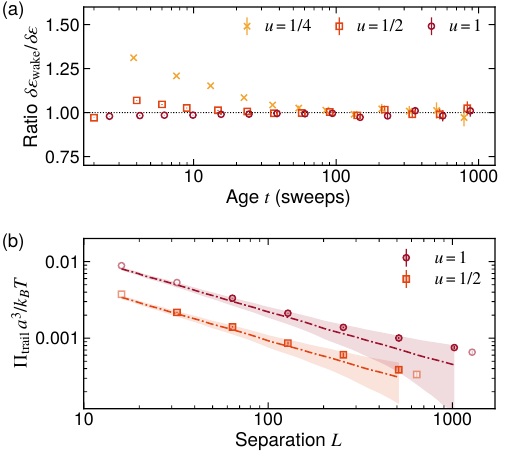}
\caption{\textbf{The Ising wake is a critical quench, and the force reads its deficit.} The wake reproduces the homogeneous quench once $ut\gg\xi(t)$, and the trailing force follows the quench deficit at age $L/u$. (a)~Bond-energy deficit of the stationary wake divided by that of the homogeneous $256^3$ quench at the same age, for $u=1/4$, $1/2$, and $1$ (orange crosses, vermillion squares, crimson circles), averaged in logarithmic age bins, with $68\%$ intervals from a joint bootstrap over time blocks, quench replicas, and the equilibrium reference. The dotted line marks unity. The early bins at $u=1/4$ lie outside the window $ut\gg\xi(t)$. (b)~Interaction force on the trailing plate versus separation at $u=1/2$ (squares) and $u=1$ (circles), with statistical errors, in units of $k_BT/a^3$, and the law $\mathcal C_u\,\delta\varepsilon(L/u)$ fitted over $64\le L/u\le1024$ (dash-dotted lines). Faded open symbols lie outside this window. Bands show the uncertainty of the isolated-plate reference, which shifts all points of one speed together and reaches the lower axis where it exceeds the force. The points are drawn at its central value, and the fits allow for this common shift. The fitted law is drawn up to $L/u=1024$, the length of the quench record.}
\label{fig:S-ising}
\end{figure}

\textit{Runs and finite-size control.} The homogeneous quench uses 96 independent $256^3$ replicas and 32 independent $192^3$ replicas from $s\equiv0$ through 1024 sweeps. Its second-moment correlation length at $t=1024$ is $\xi=27.8$, with upper $95\%$ bound $41$. Hence $L_\perp=L_c=256$ exceeds six correlation lengths at all ages $t\le1024$ used in the fits. Each stationary case at $L_\perp=256$ averages two independent runs of 8192 sweeps, of which the first 2048 are discarded, so that each run averages its $256^2$ cross section over 6144 stationary sweeps. The separations are $L=16,\dots,1280$ at $u=1$, $L=16,\dots,640$ at $u=1/2$, and $L=320$ at $u=1/4$. Equilibrium references come from periodic cubes $L_c=32$--$192$ with three independent runs each, sampled with additional cluster moves~\cite{Wolff1989} that are not part of the dynamics. Errors are obtained by resampling complete replicas and blocks of 512 sweeps of the stationary records, with one equilibrium-reference draw shared by all ages and speeds.

\textit{Checks of the dynamics and of the translation.} The heat-bath probabilities reproduce the Boltzmann weights and conditional detailed balance to machine precision. The work of \cref{eq:S-work} equals a full-Hamiltonian finite difference to the same precision. An independent implementation in which the plates move upstream through a static lattice reproduces the translated configurations site by site for three translation schedules, together with every work value. Replacing the spins by a massive Gaussian field with Gibbs updates on a small box with two plates, the translation scheme reproduces the exact covariance of the two-phase checkerboard map, solved independently as a discrete Lyapunov equation, within $1.8$ standard errors for all tested observables. The equilibrium bond energy at $L_c=32$--$192$ agrees with the infinite-volume value $0.602111(1)$ and its finite-size correction~\cite{Hasenbusch2010b} within $0.9$ standard errors.

\textit{Quench exponent and wake.} The bond-energy deficit of the quench, fitted over $16\le t\le1024$ with the form $\propto(t-t_0)^{-p}$, gives $p=0.6999(47)$ at $L_c=256$ and $0.695(11)$ at $L_c=192$, with $\chi^2/\text{dof}=0.73$ and $0.42$. Without a time shift the late window $256\le t\le1024$ gives $0.695(21)$, and the occupancy $\avg{s^2}$, a second energy-like observable, gives $0.699(22)$. These values agree with $(d-1/\nu)/z=0.6978(5)$ for $\nu=0.62997097(12)$~\cite{Chang2025} and $z=2.0245(15)$~\cite{Hasenbusch2020}. In the stationary wake, on the same age window, the bond-energy exponents are $0.697(37)$ at $u=1$, $0.654(45)$ at $u=1/2$, and $0.753(67)$ at $u=1/4$. Evaluated on identical age grids, they differ from the quench exponent by $0.00(4)$, $-0.04(5)$, and $0.06(7)$, and the two independent runs agree within $0.4$ standard errors. The deficits themselves approach the quench, within $3\%$ beyond $t\approx40$ at $u=1/2$ and $1$ and beyond $t\approx90$ at $u=1/4$ [\cref{fig:S-ising}(a)]. The force analysis uses ages $t\ge64$, where the window of \cref{eq:S-window} is reached at both speeds.

The trailing plate is attracted toward the leading plate. \textbf{For ages $64\le L/u\le1024$ its interaction force is proportional to the quench deficit}, $\Ptr=\mathcal C_u\,\delta\varepsilon(L/u)$, with $\mathcal C_1=0.2021(36)$ and $\chi^2/\text{dof}=1.12$ at $u=1$ and $\mathcal C_{1/2}=0.1392(33)$ and $\chi^2/\text{dof}=0.36$ at $u=1/2$, from fits with errors in both variables and the full covariance of the shared reference. An added intercept is consistent with zero, $(3.3\pm3.6)\times10^{-4}$ and $(0.9\pm1.7)\times10^{-4}$. A power-law fit to the force alone over the same window, again with the full covariance of the shared reference, gives $0.72(7)$ at $u=1$ and $0.64(6)$ at $u=1/2$, from the 503 and 509 of 512 bootstrap realizations in which all forces are positive. \Cref{fig:interacting}(c) and \cref{fig:S-ising}(b) draw the forces at the central reference, from which both fits at $u=1$ differ by a common shift of about one reference standard deviation. The coefficients $\mathcal C_u$ are lattice matching constants of the erasure work and depend on the speed, as expected for a drift layer of lattice width (\cref{sec:S-scaling}). \Cref{fig:S-ising}(b) shows the same forces against $L$ together with the proportional law.

\section{Nematic realization: model, deficit--correlation identity, and predictions}
\label{sec:S-nematic}
This section supports the nematic proposal of \cref{sec:experiment} and \cref{em:nematic}. It sets up the model, proves \cref{eq:em-identity}, and describes how the optical predictions of \cref{fig:nematic} were computed.

\textit{Model.} The director fluctuations $\delta\bm n$ about a uniform director $\bm n_0$ have the Frank energy with constants $K_{11}$, $K_{22}$, and $K_{33}$, vanish at the strongly anchoring cell walls $z=0,h$, and acquire the restoring energy density $\epsilon_0\Delta\epsilon E^2|\delta\bm n|^2/2$ where a field $E$ parallel to $\bm n_0$ acts ($\Delta\epsilon>0$). This section uses SI units, with $k_BT$ the thermal energy. Eliminating the incompressible Stokes flow from the linear Ericksen--Leslie equations~\cite{Orsay1969}, including backflow, gives a positive self-adjoint mobility $M$, so that $\partial_t\delta\bm n=-MH\delta\bm n+\bm\zeta$ with $\avg{\bm\zeta(t)\bm\zeta^\dagger(t')}=2k_BTM\delta(t-t')$, where $H$ is the quadratic Frank-plus-field operator~\cite{deGennes1993}. The director obeys no conservation law, its fluctuations are Goldstone modes in the bulk, and a field slab erases them in place. A slab switched in sequence along stripe electrodes inside the cell is a plate translated through a medium at rest. Its fringe fields also exert the torque $\epsilon_0\Delta\epsilon E_xE_z$ on the mean director, which the predictions below include.

\textit{Deficit and correlation.} Write $A=MH$ and $C_{\rm eq}=k_BTH^{-1}$, so that $AC_{\rm eq}=C_{\rm eq}A^\dagger=k_BTM$, which expresses detailed balance. After a quench to $\delta\bm n=0$ the covariance at age $t$ is $C_{\rm eq}-\ee^{-At}C_{\rm eq}\ee^{-A^\dagger t}=C_{\rm eq}-\ee^{-2At}C_{\rm eq}$. For any linear observable $O=\bm v^\dagger\delta\bm n$, including an optical signal with an arbitrary depth kernel, the missing variance is therefore $\bm v^\dagger\ee^{-2At}C_{\rm eq}\bm v=\avg{O(2t)O^*(0)}_{\rm eq}$. Normalized by the equilibrium variance,
\begin{equation}
 R(t)\equiv1-\frac{\avg{|O|^2}_t}{\avg{|O|^2}_{\rm eq}}=f_{\rm eq}(2t),
 \label{eq:S-identity}
\end{equation}
\textbf{the deficit at age $t$ equals the equilibrium autocorrelation at lag $2t$}, for any anisotropy, backflow, anchoring, or uniform bias field. In the wake of a moving slab the age is $x/u$, which gives \cref{eq:em-identity}, up to corrections from the drift, of order $\ell_u/x$, from the finite measurement window, and from an incomplete erasure. A field that leaves the covariance $C_r$ at release adds $-\bm v^\dagger\ee^{-At}C_r\ee^{-A^\dagger t}\bm v/\avg{|O|^2}_{\rm eq}$ to the right side, which a uniform field pulse switched off in the same sample measures directly.

\begin{figure}[t]
\includegraphics{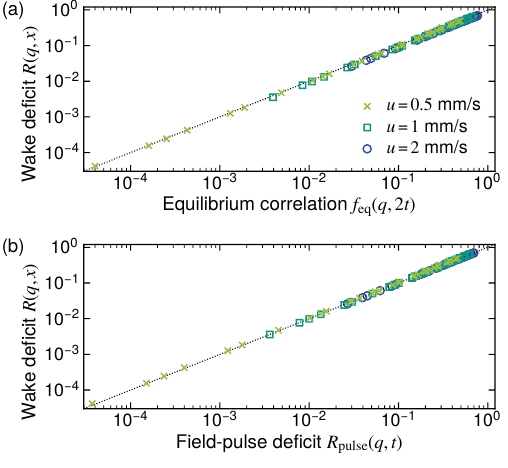}
\caption{\textbf{The nematic wake obeys the deficit--correlation identity.} The fraction of the fluctuation spectrum still missing behind a moving field slab equals the equilibrium correlation at twice the age, up to the incomplete reset that a field pulse captures. Mid-dwell spectral deficit $R(q,x)$ of the wake of the depth-weighted optical signal in the $20~\mu$m homeotropic 5CB cell of \cref{fig:nematic}(b) (graded stripes of $0.21$~V/$\mu$m rms over $140~\mu$m, $12^\circ$ oblique phase readout) versus (a)~the equilibrium intermediate scattering function $f_{\rm eq}(q,2t)$ and (b)~the deficit $R_{\rm pulse}(q,t)$ after a uniform field pulse of the slab's duration in the same cell, both with the same optical kernel and window, for $u=0.5$, $1$, and $2$~mm/s (yellow-green crosses, teal squares, indigo circles), $q_y=0.12$--$0.20~\mu$m$^{-1}$, $q_x=0$, $0.08$, and $0.16~\mu$m$^{-1}$, and $x=25$--$400~\mu$m. Ages $t=(x+10~\mu{\rm m})/u$ count from the half-voltage edge of the slab. All points have $\Pe_x=ux/D\ge22$ for the largest director diffusivity of the model, $D=564~\mu$m$^2$/s. The dotted lines mark equality.}
\label{fig:S-nematic}
\end{figure}

\textit{Optical prediction.} In a planar cell at normal incidence the first-order optical signal of $\delta\bm n$ selects depth modes with $q_z\simeq k_0\Delta n=2.1~\mu$m$^{-1}$ at $546$~nm, which relax within milliseconds. In a planar $50~\mu$m cell, at $q_y=0.23~\mu$m$^{-1}$ and $x=50~\mu$m behind a slab moving at $0.5$~mm/s, the deficit of this signal is $1.0\times10^{-4}$, whereas that of the depth-averaged director is $0.36$. In the homeotropic cell, $\bm n_0\parallel\hat{\bm z}$, light incident from air at the angle $\theta$ in the $(y,z)$ plane has an extraordinary wave number that a tilt $\delta n_y$ changes by $-[1-(n_o/n_e)^2]k_0\sin\theta\,\delta n_y$, with a depth kernel that is uniform at $q=0$. A compensator sets the balanced polarimeter to phase quadrature, so the signal is linear in the depth-weighted $\delta n_y$. The fringe fields of a slab tilt the mean director, which changes both the fluctuation dynamics and the optical kernel. With external electrodes behind $30~\mu$m walls in a $50~\mu$m cell, the deficit $75~\mu$m behind the slab exceeds $f_{\rm eq}$ by $0.37$--$0.62$ at $0.25$--$1$~mm/s, and with sharply switched in-cell stripes the linearized dynamics about the tilted texture becomes unstable. For the $20~\mu$m cell with graded stripes we compute the electrostatic field of the switched stripes, the nonlinear mean director over a switching cycle with advection, elasticity, no-slip backflow, and strong anchoring, and the periodic stationary covariance of the fluctuations about this texture. We project it on the optical kernel of the tilted director and on a Gaussian window of power width $15~\mu$m. The matched $f_{\rm eq}$ and the pulse comparator, which holds the plateau field for $120~\mu{\rm m}/u$, use the same kernel and window, with ages counted from the trailing half-voltage edge. \Cref{fig:S-nematic} shows that the wake follows both comparators over four decades. Beyond $35~\mu$m and across the three values of $q_x$, its largest deviation from the pulse is $0.036$, and that from $f_{\rm eq}$ is $0.03$ at $0.5$ and $1$~mm/s and $0.07$ at $2$~mm/s. Refining the director basis, the longitudinal modes, and the time steps changes the main deficit by $4\times10^{-5}$. The simulated measurement of \cref{fig:nematic}(b) draws, in each state, thirty passes of $10$~s at $100$ frames/s and $1$~ms exposure, each with six independent complex Fourier amplitudes that are Gaussian with the exact lag covariance of the wake or of equilibrium. It adds shot noise for $400$ photoelectrons per $0.65~\mu$m pixel, read noise of $1.5$ electrons rms per camera, and technical noise carrying $20\%$ of the equilibrium signal power. A separately recorded noise floor is subtracted, and the standard errors follow from resampling whole passes. The leading remaining systematic effects are the alignment of the opposed stripes, the calibration of the voltage ramps and of the window position, for which $1~\mu$m shifts the deficit at $75~\mu$m by about $0.004$, and polarization and focus drift. \textit{Material parameters.} We take $K_{11},K_{22},K_{33}=5.9,3.7,8.7$~pN and the director diffusivities measured for 5CB in Ref.~\cite{Majumdar2011}, Leslie viscosities from the 5CB literature~\cite{Skarp1980}, $\Delta\epsilon=12$, and $n_e=1.7232$, $n_o=1.5411$ at $546$~nm~\cite{Li2004}, at $T=298$~K. Alternative viscosity sets change the deficits of an ideal slab by less than $10\%$, and both comparators, measured in the same sample, carry this uncertainty with them.

\section{A gapped spectrum that does not bound the trailing force}
\label{sec:S-spectrum}
This section supports the statement in \cref{sec:gap} that the medium between hard plates is gapped while the trailing force is algebraic. Write \cref{eq:model} as $\partial_t\phi=-\mathcal L\phi+\eta$. For transverse wave vector $\bm q$, the transformation $\phi=\ee^{k_ux}\psi$ with $k_u=u/2D$ maps $\mathcal L$ on the interval with Dirichlet conditions onto a Hermitian operator. Its decay rates are
\begin{equation}
 \gamma_n(q)=D(q^2+m^2)+\frac{u^2}{4D}+\frac{D\pi^2n^2}{L^2},\qquad n=1,2,\dots,
 \label{eq:S-gap}
\end{equation}
so every response mode decays at least at the rate $\gamma_*=u^2/4D$, uniformly in $L$ and also at $m=0$. The right eigenfunctions carry the common factor $\ee^{k_ux}$ and accumulate at the trailing plate, the continuum form of the imaginary-gauge mechanism of the non-Hermitian skin effect~\cite{Hatano1996,Hatano1997,Okuma2020,Qin2024,Shen2025,Yan2025,Yan2026}.

\textbf{The gap does not bound the response over the transit time.} The gauge transformation $\ee^{k_ux}$ has condition number $\ee^{k_uL}=\ee^{uL/2D}$ on the interval, so the spectral theorem for the Hermitian representation gives
\begin{equation}
 \|U(t)\|\le\ee^{uL/2D}\,\ee^{-\gamma_*t}.
 \label{eq:S-bound}
\end{equation}
At the transit time $t=L/u$ the right-hand side equals $\ee^{uL/4D}$, and it falls below one only for $t>2L/u$. The trailing interaction is the missing tail of noise older than $L/u$, carried by responses that cross the interval within the transit time, before this bound becomes informative. Such a separation between spectral gap and relaxation time is a known feature of non-normal generators~\cite{Reddy1994,Trefethen2005,Mori2020,Haga2021}. Here it appears in a stationary mechanical observable. The gap does control the leading plate, which is reached only by fluctuations that work against the drift, and whose force decays exponentially, \cref{eq:S-lead}.

The same bound holds for the order-parameter response of the large-$N$ field. Because $C(x,x)\ge0$, the self-consistent mass term obeys $m^2(x)\ge-gC_{\rm b}$, and the Hermitian representation of the response satisfies
\begin{equation}
 \ee^{-ux/2}\mathcal L\,\ee^{ux/2}\ \ge\ \frac{u^2}{4}-gC_{\rm b}
 \label{eq:S-Ngap}
\end{equation}
in units $D=1$, positive for weak coupling uniformly in $L$. On the lattice of \cref{sec:S-largeN} the corresponding bound is $2-2\sqrt{1-u^2/4}-gC_{\rm b}$ for $0<u<2$ and $2-gC_{\rm b}$ at $u=2$.

\section{Numerical evaluation and checks of the exact Gaussian forces}
\label{sec:S-numerics}
This section documents how the exact Gaussian forces in \cref{fig:gaussian} and \cref{fig:S-soft} were evaluated and checked. The trailing force follows from the subtracted resolvent, \cref{eq:S-subtraction}, by two-dimensional Gauss--Legendre quadrature in $(q,\omega)$. An independent real-time evaluation uses \cref{eq:S-upkernel,eq:S-images} and includes the analytic power-law tail of the time integral. The real-time form has only positive terms and evaluates the exponentially small leading-plate force without cancellation.

In units $T=D=L=1$ the trailing-plate magnitudes at $u=1,10,100$ are $0.12621$, $6.3282$, and $1623.0$. \textbf{The frequency and real-time evaluations agree to better than $10^{-10}$ in relative terms at $u=1,3,10,30,100$}, and increasing the quadrature order from 360 to 540 nodes leaves these values unchanged. At $u=0$ the frequency result reproduces \cref{eq:S-equilibrium}. At $u=100$ the leading-plate magnitude is $4.0442\times10^{-62}$. For every plotted finite-pinning point, refinement from 320 to 480 and 720 nodes changes the interaction by less than $3.1\times10^{-13}$ in relative terms, and for every massive point refinement from 360 to 540 nodes changes it by less than $2.6\times10^{-13}$.
\nocite{Chen2026}

\end{document}